\documentclass[a4paper,11pt]{article}
\usepackage[left=3.17cm,right=3.17cm,top=2.54cm,
headheight=0.5cm,headsep=0.54cm,bottom=2.54cm,footskip=0.79cm
]{geometry}

\usepackage{amsmath,amsthm,amssymb,cite}

\usepackage{hyperref}

\newtheorem{corollary}{Corollary}

\newtheorem{lemma}{Lemma}
\newtheorem{proposition}{Proposition}
\newtheorem{theorem}{Theorem}
\newtheorem{example}{Example}

\begin{document}

\title{Spectral Distances in Finite-Dimensional Spectral Triples: Unitary Invariance, Contractivity, and Optimal Elements 
}

\author{Bing-Sheng Lin$^{1,2,\,}$\thanks{Corresponding author. 
		E-mail address: sclbs@scut.edu.cn}, Ji-Hong Wang$^{3}$\\
	\small $^{1}$ School of Mathematics, South China University of Technology,
	Guangzhou 510641, China\\
	\small $^{2}$ Institute for Mathematics, Astrophysics and Particle Physics,\\
	\small  Radboud University Nijmegen, Heyendaalseweg 135, 6525 AJ Nijmegen, The Netherlands\\
	\small $^{3}$ Guangzhou University of Software, Guangzhou 510990, China
}

\date{December 8, 2026}

\maketitle

\begin{abstract}
	In this paper, we investigate the relationships among unitary invariance, the structure of optimal elements, and contractivity of Connes spectral distances for finite-dimensional spectral triples over full matrix algebras. Assuming that the representation is unital and that the spectral distance is finite between every pair of states, we prove that unitary invariance of the spectral distance is equivalent to the requirement that every optimal element commute with the corresponding state difference. These conditions are also equivalent to contractivity of the Lipschitz seminorm under several classes of maps, including spectral pinching and bistochastic positive maps, and to contractivity of the spectral distance under all unital quantum channels.
	Under these equivalent conditions, we also derive a simplified formula for the spectral distance. As two further characterizations, we show that contractivity of the Lipschitz norm under all radial projections characterizes spectral distances proportional to the Hilbert-Schmidt distance, whereas contractivity under arbitrary quantum channels characterizes spectral distances proportional to the trace-norm distance.
	We construct explicit spectral triples realizing both types of distances. The three families of equivalent conditions coincide for $n=2$, whereas, for $n\geqslant 3$, no spectral distance can be proportional to both the Hilbert--Schmidt distance and the trace-norm distance. 
	These results connect the intrinsic metric geometry of spectral triples with symmetry and contractivity properties relevant to quantum information theory.
	These results also provide a mathematical basis for studying quantum states within the framework of noncommutative geometry.\\
	
	
\end{abstract}

\tableofcontents

\section{Introduction}\label{sec1}

Noncommutative geometry provides a framework in which geometric structures can be described in terms of algebras of observables and operators acting on Hilbert spaces \cite{Connes1994}. In this framework, a spectral triple $(\mathcal{A},\mathcal{H},\mathcal{D})$ encodes metric information through the commutators of the Dirac operator with the represented elements of the algebra. In the commutative setting of a compact Riemannian spin manifold, Connes' distance formula recovers the geodesic distance between points. In the noncommutative setting, the same formula defines a distance on the state space of an algebra, thereby extending the notion of geometric distance to quantum states \cite{Connes1}. 

The relation between metrics on state spaces and Lipschitz seminorms has been developed within the theory of compact quantum metric spaces \cite{Rieffel1999}, and the finiteness of spectral distances has also been investigated in a general setting \cite{KyedNest2024}.
Explicit computations of spectral distances have been carried out for various noncommutative spaces \cite{Bimonte,Dai,Iochum,Cagnache,Wallet,Martinetti,DAndrea,Pythagoras,Pythagoras1,Scholtz,Chaoba,Martinettip,Revisiting,Kumar,Chakraborty,Lin1,Lin2,Clare,Kumar1,LX,Lin3,Lin5,Lin4}, including finite spaces, the Moyal plane, and the fuzzy sphere. Further developments concern harmonic oscillators and noncommutative phase spaces \cite{Lin1,Lin2}, as well as finite-dimensional quantum systems and quantum information measures \cite{LX,Lin3,Lin5}. These studies illustrate that the spectral distance depends not only on the states being compared but also on the geometric data encoded by the Dirac operator. This additional geometric dependence distinguishes the spectral distance from conventional distances defined directly in terms of density matrices.

In quantum mechanics, many physical properties remain invariant under unitary transformations of states. Therefore, in order to describe quantum systems and quantum states using spectral triples and Connes spectral distances, it is natural to seek spectral triples whose induced spectral distances are unitarily invariant.
Although unitary invariance is an additional geometric symmetry rather than a physical axiom automatically satisfied by every spectral triple, it is a natural requirement from the perspective of quantum mechanics. Mathematically, unitary invariance means that every unitary conjugation induces an isometry of the state space equipped with the spectral distance \cite{Martinettip}, thereby imposing a strong constraint on the metric structure of the spectral triple.

In quantum information theory, the trace-norm distance and the Hilbert-Schmidt distance are two widely used measures of distinguishability between quantum states \cite{Nielsen,Watrous2018}. Both are invariant under simultaneous unitary conjugation of the states. However, they possess different contractivity properties: the trace-norm distance is contractive under arbitrary quantum channels, whereas the Hilbert-Schmidt distance does not generally have this property. These observations motivate the question of which properties of a spectral triple ensure that its associated spectral distance exhibits analogous symmetries and contractivity properties.

Another important issue is the structure of the optimal elements appearing in Connes' distance formula. In finite-dimensional matrix algebras, calculating a spectral distance amounts to maximizing a linear functional subject to a constraint on the operator norm of a commutator. Even when the algebra and Dirac operator are explicitly given, the optimization can be difficult. If an optimal element commutes with the difference of the two states, the two matrices can be simultaneously diagonalized, which greatly simplifies the optimization. A stronger condition is that an optimal element, after removal of its scalar part, is proportional to the state difference. It is therefore natural to ask whether these properties of optimal elements can be characterized by intrinsic symmetries or contractivity properties of the spectral geometry.

In this work, we address these questions for finite-dimensional spectral triples over the full matrix algebra $\mathcal{A}=\mathbb{M}_n(\mathbb{C})$, with a unital representation and finite spectral distances between every pair of states. By restricting the Lipschitz seminorm to the real vector space of traceless Hermitian matrices, we obtain a norm whose dual determines the spectral distance. This formulation allows us to connect the geometry of the Lipschitz unit ball, the structure of optimal elements, and the action of linear maps on observables and states.

Our first main result establishes a family of equivalent conditions characterizing unitary invariance of the spectral distance. In particular, we prove that the existence of at least one commuting optimal element for every state pair is equivalent to the requirement that every optimal element commute with its corresponding state difference. These conditions are also equivalent to contractivity of the Lipschitz seminorm under spectral pinching, mixed-unitary maps, unital quantum channels, and bistochastic positive maps. On the state space, they are equivalent to contractivity of the spectral distance under all unital quantum channels. Furthermore, we show that these conditions permit a reduction of the optimization problem from a matrix unit sphere of dimension $n^2-2$ to an eigenvalue unit sphere of dimension $n-2$.

Our second main result concerns proportional optimal elements. We prove that the existence of a proportional optimal element for every pair of distinct states is equivalent to contractivity of all radial projections with respect to the Lipschitz norm. These conditions characterize Lipschitz norms proportional to the Hilbert-Schmidt norm and, equivalently, spectral distances proportional to the Hilbert-Schmidt distance. Moreover, under these conditions, the traceless optimal element for each distinct state pair is unique.

Our third main result characterizes spectral distances that are proportional to the quantum trace distance. We show that this property is equivalent to contractivity of the Lipschitz seminorm under all unital completely positive maps, and even under all unital positive maps. It also holds when the Lipschitz seminorm is proportional to the spectral diameter of a Hermitian observable. We also construct explicit spectral triples realizing the Hilbert--Schmidt and trace-norm distances.

This paper is organized as follows. In Section~\ref{sec2}, we introduce the basic definitions and properties of spectral triples and spectral distances. In Section~\ref{sec3}, we establish the equivalence between unitary invariance and the existence of commuting optimal elements. In Section~\ref{sec4}, we  investigate the relation between unitary invariance and contractivity under various maps. We combine the corresponding equivalences into a main theorem in Section~\ref{sec5}. In Section~\ref{sec6}, we derive a simplified formulation for unitarily invariant spectral distances. Section~\ref{sec7} studies proportional optimal elements, radial projections, and the Hilbert-Schmidt distance. Section~\ref{sec8} investigates contractivity under arbitrary quantum channels and the trace-norm distance, including explicit models and dimension-dependent results. Some discussion and conclusions are given in Section~\ref{sec9}.

\section{Basic Definitions and Properties}\label{sec2}

In the framework of noncommutative geometry \cite{Connes1994}, a noncommutative space can be described by a spectral triple $(\mathcal{A}, \mathcal{H}, \mathcal{D})$, where
$\mathcal{A}$ is an involutive algebra acting on a Hilbert space $\mathcal{H}$
through a representation $\pi$, and the Dirac operator $\mathcal{D}$ is a
self-adjoint, densely defined operator on $\mathcal{H}$ which satisfies the following conditions:

(1). $\mathcal{D}$ may be an unbounded operator
but $[\mathcal{D}, \pi (a)]$ is bounded for every $a \in \mathcal{A}$;

(2). $\mathcal{D}$ has a compact resolvent satisfies the following compactness condition: for
$\lambda \in \mathbb{C} \setminus \mathbb{R}$, $(\mathcal{D}- \lambda)^{- 1}$
is compact when the algebra $\mathcal{A}$ is unital or $\pi (a)  (\mathcal{D}-
\lambda)^{- 1}$ is compact if $\mathcal{A}$ is non-unital.

A \textit{state} $\psi$ on the algebra $\mathcal{A}$ is a linear functional $\psi : \mathcal{A} \to
\mathbb{C}$ that is positive, i.e., $\psi (a^{\ast} a) \geqslant
0$ for every $a \in \mathcal{A}$, and has norm $1$. In the finite-dimensional setting, a quantum state $\psi$ can also be represented by a density operator $\rho \in \mathcal{A}$, where $\rho \geqslant
0$ and $\mathrm{Tr} \rho = 1$.
Define the set of density operators
\[ \mathcal{S}= \{\rho \in \mathcal{A} : \rho = \rho^{\ast} \geqslant 0, \mathrm{Tr}
   \rho = 1\}, \qquad \rho \in \mathcal{S}. \]

In the present work, we mainly consider finite-dimensional quantum states and therefore take
\begin{equation}
  \mathcal{A} = \mathbb{M}_n (\mathbb{C}), \quad n \geqslant 2, \quad 0 < \dim \mathcal{H}<
  \infty .
\end{equation}
We also require the representation $\pi : \mathcal{A} \longrightarrow B
(\mathcal{H})$ to be a unital $\ast$-representation, $\pi (\mathbb{I}_n) = \mathbb{I}_{\mathcal{H}}$.

The action of the state $\psi$ on an element $a \in \mathcal{A}$ can be written as
\begin{equation}
  \psi (a) = \mathrm{Tr} (\rho a) .
\end{equation}
Define the \textit{Lipschitz seminorm}
\begin{equation}
  \label{eq:L} L_\mathcal{D} (a) = \|[\mathcal{D}, \pi (a)]\|_{op}, \qquad a \in \mathcal{A} .
\end{equation}
Given the states $\rho$ and $\sigma$, define their \textit{state difference} by $\Delta = \rho - \sigma$. Then the \textit{Connes spectral distance} between quantum states $\rho$ and $\sigma$ is
\begin{equation}
  \label{eq:distance} d_\mathcal{D} (\rho, \sigma) = \sup_{\|[\mathcal{D}, \pi (a)]\|_{op}
  \leqslant 1} | \mathrm{Tr} (\Delta a) | = \sup_{\substack{a = a^{\dag}\\ L_\mathcal{D}
  (a) \leqslant 1}} \mathrm{Tr} (\Delta a) .
\end{equation}
The inequality $L_\mathcal{D} (a) = \|[\mathcal{D}, \pi (a)]\|_{op} \leqslant 1$ is also called
the \textit{ball condition}.

Obviously, we have
\[ d_\mathcal{D} (\rho, \sigma) = d_\mathcal{D} (\sigma, \rho) . \]

If $a_o = a_o^{\dag}$ satisfies
\[ L_\mathcal{D} (a_o) \leqslant 1, \qquad \mathrm{Tr} (\Delta a_o) = d_\mathcal{D} (\rho, \sigma), \]
it is called an \textit{optimal element} for the state pair $(\rho, \sigma)$, or simply an \textit{optimizer}.

When $\rho$ and $\sigma$ coincide, $d_\mathcal{D} (\rho, \sigma) = 0$, and the state difference is $\Delta = \rho - \sigma=0$.
In this case, every feasible element is optimal and commutes with the zero state difference. In what follows, we therefore restrict our discussion of nontrivial optimal elements to distinct states.

\textit{Unitary invariance} of the Connes spectral distance means that, with $\pi, \mathcal{D}$ fixed, for any two states $\rho,
\sigma$, we have \cite{Lin3}
\begin{equation}
	d_\mathcal{D} (U \rho U^{\dag}, U \sigma U^{\dag}) = d_\mathcal{D} (\rho, \sigma), \quad U \in
   \mathcal{U} (\mathcal{A}) .
 \end{equation}
In the present work, we restrict our analysis to finite spectral distances.

The quantum trace distance and the Hilbert-Schmidt distance are two widely used distance measures in quantum information theory \cite{Nielsen}. They are defined, respectively, by
\begin{equation}
d_\mathrm{tr} (\rho, \sigma):=\|\Delta\|_1 = \mathrm{Tr} \sqrt{\Delta^{\dag} \Delta}, \qquad d_\mathrm{HS} (\rho, \sigma):=\|\Delta\|_2 = \sqrt{\mathrm{Tr}
	(\Delta^{\dag} \Delta)},
\end{equation}
where $\Delta = \rho - \sigma$.
Note that we omit the
conventional factor $\frac{1}{2}$
in the definition of the trace distance for simplicity.

It is easy to verify that both distance measures are unitarily invariant.
Therefore, it is therefore natural to investigate spectral triples whose Connes spectral distances coincide with the quantum trace distance or the Hilbert-Schmidt distance.

Since the representation $\pi$ is unital, we have
\begin{equation}
  \label{eq:scalar} L_\mathcal{D}  (a + c\mathbb{I}_n) = L_\mathcal{D} (a), \qquad \mathrm{Tr} (\Delta (a +
  c\mathbb{I}_n)) = \mathrm{Tr} (\Delta a) \quad (c \in \mathbb{R}, a = a^{\dag}) .
\end{equation}
Therefore, the above calculations can generally be restricted to traceless Hermitian matrices.

Define the set
\begin{equation}
  \label{eq:V} V = \{x \in \mathbb{M}_n (\mathbb{C}) : x = x^{\dag}, \mathrm{Tr} (x) = 0\},
\end{equation}
and the \textit{Lipschitz unit ball}
\begin{equation}
  \label{eq:ball} B = \{x \in V : L_\mathcal{D} (x) \leqslant 1\} .
\end{equation}
The Connes spectral distances can then be computed over $B$.

\begin{lemma} \label{lem:statediff} Every nonzero $T \in V$ can be written as $T = s (\rho -
  \sigma)$, where $s > 0$ and $\rho, \sigma$ are states with orthogonal supports. It can also be written as a positive multiple of the difference of two strictly positive states.
  \end{lemma}

\begin{proof} By spectral decomposition, we have
  \[ T = T_+ - T_-, \]
  where $T_{\pm} \geqslant 0$ and $T_+ T_- = 0$. $\mathrm{Tr}(T)=0$ and $T \ne 0$ imply
  \[ s: = \mathrm{Tr} T_+ = \mathrm{Tr} T_- > 0. \]
  Taking the states
  \[ \rho = \frac{T_+}{s}, \quad \sigma = \frac{T_-}{s}, \]
  we have $\mathrm{Tr} (\rho) =\mathrm{Tr}
  (\sigma) = 1$, $\rho \sigma = 0$, and $T = s (\rho - \sigma)$.
  
  Alternatively, one may take
  \[ \rho_{\epsilon} = \frac{\mathbb{I}_n}{n} + \epsilon \frac{T}{2}, \quad \sigma_{\epsilon} = \frac{\mathbb{I}_n}{n} - \epsilon \frac{T}{2}, \]
  where $0 < \epsilon < \frac{2}{n \|T\|_{op}}$. It is easy to verify that $\mathrm{Tr} (\rho_{\epsilon})
  =\mathrm{Tr} (\sigma_{\epsilon}) = 1$.  Their smallest eigenvalues are at least $\frac{1}{n} - \epsilon \frac{\|T\|_{op}}{2}$, so we have $\rho_{\epsilon}, \sigma_{\epsilon} > 0$. Hence, $T =
  \frac{1}{\epsilon} (\rho_{\epsilon} - \sigma_{\epsilon})$.
  \end{proof}

By Lemma \ref{lem:statediff}, every nonzero element
$T\in V$ can be written as a positive multiple
of a state difference $\Delta=\rho-\sigma$.
Conversely, every state difference belongs to $V$.
Consequently, properties of state differences that
are invariant under positive scalar multiplication
can equivalently be formulated in terms of nonzero
elements of $V$.

Hence, in what follows, any statement involving a state difference will, without further comment, be regarded as an equivalent statement concerning some $T \in V$.

\begin{lemma} Assume that the spectral distance between any two states is finite. Then the following statements hold:
\begin{enumerate} 
\item $\{a = a^{\dag} : L (a) = 0\} =\mathbb{R}\mathbb{I}_n$;
\item $L|_V$ is a norm. 
\end{enumerate} Moreover, there exist constants $0 < m \leqslant M < \infty$ such that
  \begin{equation}
    \label{eq:normequi} m \|x\|_2 \leqslant L (x) \leqslant M \|x\|_2, \qquad x \in V.
  \end{equation}
\end{lemma}

\begin{proof}
1. Assume that the spectral distance between every pair of states is finite. If there exists a nonscalar self-adjoint matrix $a$ satisfying $L (a) = 0$, one may choose pure states $\rho, \sigma$ corresponding to its largest and smallest eigenvalues, respectively, such that
  \[ \mathrm{Tr} ((\rho - \sigma) a) = \lambda_{\max} (a) - \lambda_{\min} (a)
     > 0. \]
  Since $L (ta) =t L (a) = 0$ for every $t > 0$, the definition of spectral distance gives
  \[ d (\rho, \sigma) \geqslant \mathrm{Tr} ((\rho - \sigma) ta)= t (\lambda_{\max} (a) - \lambda_{\min} (a))
     \longrightarrow \infty, \]
  contradicting the assumption.
  
  Therefore,
  \[ \{a = a^{\dag} : L (a) = 0\} =\mathbb{R}\mathbb{I}_n . \]
  In fact, a similar result can be found in Ref.~\cite{KyedNest2024}.

 2. 
  Since every self-adjoint matrix $a$ admits a unique decomposition
  \[ a = x + c\mathbb{I}_n, \qquad x \in V, \]
  and $L (a) = L (x)$, we obtain
  \[ \{a = a^{\dag} : L (a) = 0\} =\mathbb{R}\mathbb{I}_n \Longleftrightarrow \ker
     (L|_V) = \{0\} . \]
  Since $L$ is a seminorm, this is  equivalent to $L|_V$ being a norm.
  
  3. Consider the Hilbert-Schmidt unit sphere $S = \{x \in V : \|x\|_2 = 1\}$. Since $V$ is a finite-dimensional real vector space, $S$ is compact. Moreover, since $L|_V$ is a norm, $L$ is continuous on $V$. Therefore, $L$ attains its maximum and minimum on $S$. Define
  \begin{equation}
    \label{eq:finite-mM} m = \min_{x \in S} L (x), \qquad M = \max_{x \in S} L
    (x) .
  \end{equation}
  We have $0 < m \leqslant M < \infty$.
  
  Take any nonzero $x \in V$. Since
  \[ \frac{x}{\|x\|_2} \in S, \]
  by the definitions of $m$ and $M$, we have
  \[ m \leqslant L \left( \frac{x}{\|x\|_2} \right) \leqslant M. \]
  Therefore,
  \begin{equation}
    m \|x\|_2 \leqslant L (x) \leqslant M \|x\|_2, \qquad \forall x \in V.
  \end{equation}
The inequality also holds for $x=0$.
\end{proof}

Since $L|_V$ is a norm and $V$ is a finite-dimensional real vector space, by the standard properties of closed unit balls in finite-dimensional normed spaces \cite{Robinson2020}, the set
\[ B = \{x \in V : L (x) \leqslant 1\} \]
is compact and convex. Furthermore, since $B = - B$ and
$ \{x \in V : L (x) < 1\} \subseteq B$,  $B$ is centrally symmetric about the origin, and the origin is an interior point.

Consider an arbitrary pair of states $\rho$ and $\sigma$, and let $\Delta = \rho - \sigma \in V$. The spectral distance can be expressed as
\[ d (\rho, \sigma) = \sup_{x \in B} \mathrm{Tr} (\Delta x) . \]
Since $B$ is compact and the linear functional $x \mapsto \mathrm{Tr} (\Delta x)$ is continuous, the supremum is attained.

For any $x \in B$, we have
\[ m \|x\|_2 \leqslant L (x) \leqslant 1. \]
Therefore,
\[ \|x\|_2 \leqslant\frac{1}{m} . \]
By the Hilbert-Schmidt Cauchy-Schwarz inequality,
\begin{equation}
  \mathrm{Tr} (\Delta x) \leqslant | \mathrm{Tr} (\Delta x) |  \leqslant \| \Delta \|_2 \|x\|_2  \leqslant \frac{\| \Delta \|_2}{m} . 
\end{equation}
Taking the maximum over all $x \in B$, we obtain
\begin{equation}
  \label{eq:finite-distance-upper} d (\rho, \sigma) \leqslant \frac{\| \rho -
  \sigma \|_2}{m} .
\end{equation}

Consider $\Delta \neq 0$. Take
\begin{equation}
  \label{eq:finite-distance-test} x_0 = \frac{\Delta}{M \| \Delta \|_2}\in V .
\end{equation}
Then
\[ L (x_0) \leqslant M \|x_0 \|_2 = 1. \]
Hence $x_0 \in B$. By the definition of spectral distance,
\begin{equation}
  d (\rho, \sigma) = \sup_{x \in B} \mathrm{Tr} (\Delta x)  \geqslant \mathrm{Tr} (\Delta x_0)  = \mathrm{Tr} \left( \Delta \frac{\Delta}{M\| \Delta \|_2} \right)  = \frac{\| \Delta \|_2}{M} . 
\end{equation}
Therefore,
\begin{equation}
  \label{eq:finite-distance-lower} d (\rho, \sigma) \geqslant \frac{\| \rho -
  \sigma \|_2}{M} .
\end{equation}
Finally, we obtain
\begin{equation}
  \frac{1}{M} \| \rho - \sigma \|_2 \leqslant d (\rho, \sigma) \leqslant \frac{1}{m} \| \rho -
  \sigma \|_2 .
\end{equation}

The above inequalities also show that the spectral distance is necessarily finite whenever $\{a = a^{\dag} : L (a) = 0\} =\mathbb{R}\mathbb{I}_n$ holds or $L|_V$ is a norm.

\begin{lemma} \label{Lem3}
	For any matrices $A, C \in\mathbb{M}_n(\mathbb{C})$, we have
\begin{equation}
    | \mathrm{Tr} (AC) | \leqslant \|A\|_{op} \|C\|_1, 
    \label{eq:traceholder}
\end{equation}
\begin{equation}
    \|C\|_1  = \max_{\|Z\|_{op} \leqslant 1} | \mathrm{Tr} (ZC) |, 
    \label{eq:tracedual}
\end{equation}
\begin{equation}
	\|AC\|_1, \|CA\|_1 \leqslant \|A\|_{op} \|C\|_1 .
	\label{eq:ideal}
\end{equation}  
If $C = C^{\dag}$, then
\begin{equation}
	\|C\|_1 = \max_{\substack{Z = Z^{\dag}\\\|Z\|_{op} \leqslant 1}}
     \mathrm{Tr} (ZC) . 
\end{equation}
\end{lemma}

\begin{proof}
	See \hyperlink{lem3a}{Appendix} for a detailed proof. 
\end{proof}

\begin{lemma} \label{Lem4} Let $C$ be a nonempty compact convex set in a finite-dimensional real inner product space, with its support function defined by
  \[ h_C (T) = \max_{y \in C} \langle T, y \rangle . \]
  Then
  \[ C = \{z : \langle T, z \rangle \leqslant h_C (T), \forall T\} . \]
  In particular, two nonempty compact convex sets have the same support function if and only if they coincide.
\end{lemma}

\begin{proof} This is a direct consequence of the support-function characterization theorem for closed convex sets \cite{Rockafellar1970}. 
\end{proof}

By the above result, if $z \not\in C$, there exists $T$ such that $\langle T,
z \rangle > h_C (T)$.

Define
\begin{equation}
  \label{eq:h} h (T) = \max_{\substack{x \in V \\ L (x) \leqslant 1}}
  \mathrm{Tr} (Tx) = \max_{x \in B} \mathrm{Tr} (Tx), \qquad T \in V.
\end{equation}
By the dual representation theorem for finite-dimensional norms \cite{Rudin1991}, $h$ is the dual norm of $L|_V$, and
\begin{equation}
	\label{ltrtx} L (x) = \max_{\substack{T \in V \\ h (T) \leqslant 1}}
	\mathrm{Tr} (Tx), \qquad x \in V.
\end{equation}
The corresponding dual norm inequality is
\begin{equation}\label{hl}
	 |\mathrm{Tr}(Tx) | \leqslant h (T) L (x), \qquad T, x \in V.
\end{equation}

An optimal element of $T$ is an element satisfying
\begin{equation} 
	\mathrm{Tr} (Te) = h (T), \qquad e \in B. 
	\end{equation}
Since $B$ is compact and convex, the maximum in the spectral distance formula is attained, and hence
\begin{equation} 
	d (\rho, \sigma) = h (\rho - \sigma) = \mathrm{Tr} ((\rho - \sigma) e) . 
	\end{equation}

Denote the set of optimal elements by
\begin{equation}
  \label{eq:face} \mathcal{O} (T) = \{x \in B : \mathrm{Tr} (Tx) = h (T)\} .
\end{equation}
This is a nonempty compact convex set. $\mathcal{O} (sT) =\mathcal{O} (T)$ ($s > 0$), $\mathcal{O} (- T) = -\mathcal{O} (T)$, and $\mathcal{O} (0) = B$. The set of all self-adjoint optimal elements is $\mathcal{O} (T) +\mathbb{R}\mathbb{I}_n$.

\begin{lemma}\label{Lem5}\cite{Lin3} Consider a finite-dimensional spectral triple with a unital representation, and assume that the Connes spectral distances are all finite. A self-adjoint matrix $e$ satisfies $L (e) =
  1$ if and only if $e$ is an optimal element for some pair of distinct states. That is, the union of all sets of traceless self-adjoint optimal elements $\mathcal{O}
  (T)$ is precisely the Lipschitz unit sphere,
\begin{equation} 
	\bigcup_{T \in V \setminus \{0\}} \mathcal{O} (T) = \{x \in V : L (x) =
     1\} = \partial B, 
     \end{equation}
  where $\partial B$ denotes the boundary of $B$ in $V$. 
  \end{lemma}

Therefore, in the finite-dimensional case, the spectral distance can equivalently be expressed as
\begin{equation}
	 h (T) = \max_{\substack{x \in V \\ L (x) = 1}} \mathrm{Tr} (Tx) = \max_{x
   \in \partial B} \mathrm{Tr} (Tx) . 
\end{equation}
Since $L$ is invariant under scalar translations and $\mathrm{Tr} (T) = 0$, this can also be written as
\begin{equation}
	 h (T) = \max_{\substack{x = x^{\dag}\\ L (x) = 1}} \mathrm{Tr} (Tx), \qquad
   T \in V. 
\end{equation}
By the dual norm theorem, we also have
\begin{equation}
  \label{eq:polar} L (x) = \max_{\substack{T \in V \\ h (T) = 1}} \mathrm{Tr}
  (Tx), \qquad x \in V.
\end{equation}

In fact, by the dual norm inequality, $| \mathrm{Tr} (Tx) | \leqslant h (T) L
(x)$. Thus, when $h (T) = 1$, $\mathrm{Tr} (Tx) \leqslant L (x)$, and hence
\[ \max_{\substack{T \in V \\ h (T) = 1}} \mathrm{Tr} (Tx) \leqslant L (x) . \]
Conversely, for any nonzero $x \in V$, since $\frac{x}{L (x)} \in
\partial B$, Lemma \ref{Lem5} implies that there exists a nonzero $T_0 \in V$ such that
\[ \mathrm{Tr} \left( T_0  \frac{x}{L (x)} \right) = h (T_0) . \]
Therefore, $\mathrm{Tr} (T_0 x) = h (T_0) L (x)$. Let
\[ T = \frac{T_0}{h (T_0)} \in V. \]
Then
\[ h (T) = 1, \qquad \mathrm{Tr} (Tx) = \mathrm{Tr} \left( \frac{T_0}{h (T_0)}
   x \right) = L (x) . \]
Therefore, we obtain
\[ L (x) = \max_{\substack{T \in V \\ h (T) = 1}} \mathrm{Tr} (Tx) . \]
When $x = 0$, the conclusion is obvious.

By Lemma \ref{Lem4}, we have
\begin{equation}
     B = \{x \in V : \mathrm{Tr} (Tx) \leqslant h (T) \text{ for all } T \in V\}.
\label{bh}
   \end{equation}

Since $B$ is the unit ball of $L|_V$, for any $r > 0$,
\[ x \in rB \Longleftrightarrow L (x / r) \leqslant 1 \Longleftrightarrow L (x)
   \leqslant r. \]
Therefore, we also have
\begin{equation}
     L (x)  = \inf \{r > 0 : x \in rB\},
     \label{lxb}
\end{equation}

As a direct application of the theorem in Ref.~ \cite{Rieffel1999} on recovering a Lipschitz seminorm from a metric on the state space, we have
\begin{equation}
     L (x) = \sup_{\rho \ne \sigma}  \frac{| \mathrm{Tr} ((\rho -
     \sigma) x) |}{d (\rho, \sigma)}  \qquad (x = x^{\dag}) .
     \label{lxd}
\end{equation}

\section{Unitary Invariance and Commuting Optimal Elements}\label{sec3}
In order to describe quantum systems, we require the Connes spectral distance to be unitarily invariant. On the other hand, one of the key problems in the calculations of spectral distances is to find an optimal element. Since both the state difference $\Delta$ and the optimal element are Hermitian, they can be simultaneously diagonalized if they commute with each other. In this case, the calculations can be greatly simplified, and one only need to consider real diagonal matrices in the calculations.

It is therefore natural to investigate the relationship between unitary invariance of the spectral distance and the existence of commuting optimal elements.

If the spectral distances are unitarily invariant, then for all state pairs $\rho, \sigma$, we have
\begin{equation}
  \label{eq:UI} d (U \rho U^{\dag}, U \sigma U^{\dag}) = d (\rho, \sigma),\qquad \forall U \in \mathcal{U} (\mathcal{A}) .
\end{equation}
Since $d (\rho, \sigma) = h (\rho - \sigma)$, and $\Delta=\rho - \sigma\in V$, the above equation is equivalent to 
\begin{equation}
h (U T U^{\dag}) = h (T), \qquad T\in V.
\end{equation}

\begin{theorem}\label{thm1}  $h (UTU^{\dag}) = h (T)$ for all $T \in V$ and $U \in \mathcal{U} (\mathcal{A})$ if and only if $UBU^{\dag} = B$ for all $U \in \mathcal{U} (\mathcal{A})$. 
\end{theorem}

\begin{proof}

  Assume that for every $U \in \mathcal{U} (\mathcal{A})$, we have $\label{eq:global-ball-invariance}
  UBU^{\dag} = B$. Take any $T \in V$ and $U \in \mathcal{U} (\mathcal{A})$. It is easy to see that $UTU^{\dag}
  \in V$. By the definition of the support function,
\begin{equation}
    h (UTU^{\dag}) = \max_{a \in B} \mathrm{Tr} (UTU^{\dag} a)  = \max_{a \in B} \mathrm{Tr} (TU^{\dag} aU) . 
    \label{eq:global-support-transform}
\end{equation}
Making the substitution $b = U^{\dag} aU$, we obtain
\begin{equation}
    h (UTU^{\dag}) = \max_{a \in B} \mathrm{Tr} (TU^{\dag} aU)  = \max_{b \in U^{\dag} BU} \mathrm{Tr} (Tb) = \max_{b \in B} \mathrm{Tr} (Tb)  = h (T) . 
\end{equation}
  
  Conversely, suppose that for every $T \in V$ and $U \in \mathcal{U} (\mathcal{A})$, we have $\label{eq:global-support-invariance} h (UTU^{\dag}) = h (T)$. By \eqref{bh},
  \begin{equation}
    \label{eq:global-support-characterization} B = \left\{ a \in V :
    \mathrm{Tr} (Ta) \leqslant h (T), \quad \forall T \in V \right\} .
  \end{equation}
Let $a \in B$ and $U \in \mathcal{U} (\mathcal{A})$, and define
  \[ b = UaU^{\dag} . \]
  We show that $b \in B$. For any $T \in V$, by cyclicity of the trace,
\begin{equation}
    \mathrm{Tr} (Tb) = \mathrm{Tr} (TUaU^{\dag}) = \mathrm{Tr} (U^{\dag} TU a) . 
\end{equation}
  Since $U^{\dag} TU \in V$ and $a \in B$, the definition of the support function and the preceding assumption yield
  \[ \mathrm{Tr} (U^{\dag} TU a) \leqslant h (U^{\dag} TU) = h (T) . \]
  Therefore,
  \begin{equation}
    \label{eq:global-ball-containment} \mathrm{Tr} (Tb) \leqslant h (T), \qquad
    \forall T \in V.
  \end{equation}
  By the relation \eqref{eq:global-support-characterization}, we obtain $b = UaU^{\dag} \in B$.
  Since $a \in B$ is arbitrary, we have
  \begin{equation}
    \label{eq:global-first-inclusion} UBU^{\dag} \subseteq B.
  \end{equation}
  Since the assumption holds for all unitary matrices, we also have $U^{\dag} BU
  \subseteq B$. Conjugating both sides by $U$ gives
  \[ B \subseteq UBU^{\dag} . \]
  Combining this with \eqref{eq:global-first-inclusion}, we finally obtain
  \[ UBU^{\dag} = B, \qquad \forall U \in \mathcal{U} (\mathcal{A}) . \]
  This completes the proof.
\end{proof}

\begin{theorem}\label{thm2}  $UBU^{\dag} = B$ for all $U \in \mathcal{U} (\mathcal{A})$ if and only if $L (UaU^{\dag}) =
  L (a)$ for every self-adjoint element $a$ and every unitary operator $U$. 
\end{theorem}

\begin{proof} Suppose that for every self-adjoint matrix $a$ and every unitary matrix $U$, we have $\label{eq:global-L-invariance} L (UaU^{\dag}) = L (a)$.
For any $a \in
  B$, we have
  \[ a \in V, \qquad  L (UaU^{\dag}) = L (a) \leqslant 1. \]
  Since unitary conjugation preserves self-adjointness and the trace, $UaU^{\dag} \in V$.
  Therefore, $UaU^{\dag} \in B$. This shows that
  \[ UBU^{\dag} \subseteq B. \]
  Similarly, replacing $U$ by $U^{\dag}$ gives $U^{\dag} BU \subseteq B$. Conjugating both sides by $U$ yields $B \subseteq UBU^{\dag}$. Therefore, we have
  \[ UBU^{\dag} = B. \]

  Conversely, suppose that $UBU^{\dag} = B, \forall U \in \mathcal{U} (\mathcal{A})$. For any $a \in
  V$, the relation \eqref{lxb} gives
  \[ L (a) = \inf \{t > 0 : a \in tB\} . \]
  Now take any $a \in V$ and $U \in \mathcal{U} (\mathcal{A})$. We obtain
\begin{equation}
    L (UaU^{\dag}) = \inf \{t > 0 : UaU^{\dag} \in tB\} . 
    \label{eq:global-gauge-transform}
\end{equation}
  Note that $UBU^{\dag} = B$ implies that, for any $t > 0$,
\begin{equation}
    UaU^{\dag} \in tB \Longleftrightarrow a \in U^{\dag}  (tB) U \Longleftrightarrow a \in tB.
\end{equation}
  Thus,
\begin{equation}
    L (UaU^{\dag}) = \inf \{t > 0 : UaU^{\dag} \in tB\}  = \inf \{t > 0 : a \in tB\} = L (a) . 
\end{equation}

  Since any self-adjoint matrix can be written in the form $a + c\mathbb{I}_n$, with $a \in V$, and $L_D  (a + c\mathbb{I}_n) = L_D
  (a),$ the conclusion extends naturally to all self-adjoint matrices. Hence, for every self-adjoint matrix $a$ and every unitary matrix $U$, we have $L (UaU^{\dag}) = L (a)$.
 \end{proof}

\begin{theorem}\label{thm3}  The following conditions are equivalent: 
	\begin{enumerate}
	\item[(1)] $h (UTU^{\dag}) =
		h (T)$ for all $T \in V$ and $U \in \mathcal{U} (\mathcal{A})$;
    \item[(2)] For every pair of distinct states, every optimal element commutes with the corresponding state difference;
    \item[(3)] Every pair of distinct states admits at least one optimal element that commutes with the corresponding state difference. \end{enumerate}
\end{theorem}

\begin{proof}
	Proof of $(1) \Longrightarrow (2)$.  
  Assume that the support function is unitarily invariant, i.e., for all $T \in V$ and $U \in
  \mathcal{U} (\mathcal{A})$, $\label{eq:global-h-invariance} h (UTU^{\dag}) = h (T)$. Take any nonzero $T \in V$ and any arbitrary optimal elements $a \in \mathcal{O}
  (T)$. By the definition of an optimal element,
  \begin{equation}
    \label{eq:global-optimal-value} \mathrm{Tr} (Ta) = h (T) .
  \end{equation}
  Take an arbitrary self-adjoint matrix $K = K^{\dag} \in \mathbb{M}_n (\mathbb{C})$ and consider the one-parameter family of unitary matrices
  \[ U_t = e^{itK}, \qquad t \in \mathbb{R}. \]
Since $K$ is self-adjoint, we have $U_t^{\dag} U_t = \mathbb{I}_n$. Define the unitary orbit
 \begin{equation}
 	T_t = U_t TU_t^{\dag} = e^{itK} Te^{- itK} .
 	\label{tt}
 	\end{equation}
  Since unitary conjugation preserves self-adjointness and the trace, $T_t \in V$. By the definition of the support function, for every $t \in \mathbb{R}$,
  \[ \mathrm{Tr} (T_t a) \leqslant h (T_t) = h (U_t TU_t^{\dag}) = h (T) . \]
  At $t = 0$, we have $\mathrm{Tr} (T_0 a) = \mathrm{Tr} (Ta) = h (T)$. Therefore, the real-valued function
  \[ f (t) = \mathrm{Tr} (T_t a) \]
  attains its maximum at $t = 0$. Since $f$ is differentiable, we must have
  \begin{equation}
    \label{eq:global-derivative-zero} f' (0) = 0.
  \end{equation}

  From the definition \eqref{tt}, one can obtain
  \[ \frac{dT_t}{d t} = i [K,
     T_t], \qquad \left. \frac{dT_t}{d t} \right|_{t = 0} = i [K, T] . \]
  Therefore, we have
\begin{eqnarray*}
    f' (0) & =& \left. \frac{d \mathrm{Tr} (T_t a)}{d t} \right|_{t = 0} =\left.
    \mathrm{Tr} \left(\frac{dT_t}{d t} a\right)  \right|_{t = 0}  = i \mathrm{Tr} ([K, T] a) \nonumber\\
    & =& i \mathrm{Tr} ((KT - TK) a)  = i \mathrm{Tr} (K (Ta - aT)) = i \mathrm{Tr} (K [T, a]) = 0. 
    \label{eq:global-derivative-commutator}
\end{eqnarray*}
Taking the self-adjoint matrix $K = i [T, a]$, we obtain
  \[ \mathrm{Tr} (K^2) = \|K\|_{\mathrm{HS}}^2 = 0. \]
Hence $K = i [T, a] = 0$, i.e.,
  \begin{equation}
    \label{eq:global-all-commute} [T, a] = 0.
  \end{equation}
  Since $T \neq 0$ and $a \in \mathcal{O} (T)$ are arbitrary, this means that every optimal element associated with any nonzero $T \in V$ commute with $T$. Thus, all optimal elements for every pair of distinct states commute with the corresponding state difference.
  
Proof of $(2) \Longrightarrow (3)$.
  This is immediate.

Proof of $(3) \Longrightarrow (1)$. Assume that every pair of distinct states admits at least one optimal element commuting with its state difference.
  
  Take any $T \in V \setminus \{0\}$ and $U \in \mathcal{U} (\mathcal{A})$.
  
  Since every unitary matrix can be written as $U = e^{iK}$, where $K = K^{\dag}$, define
  \[ T_t = e^{itK} Te^{- itK}, \qquad t \in [0, 1] . \]
  For every $s \in [0, 1]$, $T_s$ admits a self-adjoint optimal element $e_s$ satisfying
  \[ \mathrm{Tr} (T_s e_s) = h (T_s), \qquad [T_s, e_s] = 0. \]
  Since $L|_V$ is a norm, its unit ball $B$ is compact, and hence its support function $h$ is Lipschitz continuous. Furthermore, since $s \mapsto T_s$ is smooth, $g (s) : =
  h (T_s)$ is Lipschitz continuous on $[0, 1]$ and is therefore differentiable almost everywhere.
  
Let $t\in(0,1)$ be a point at which $g$ is differentiable, and let $e_t$ be a commuting optimal element associated with $T_t$. Define
  \[ f (s) = \mathrm{Tr} (T_s e_t) . \]
  By the definition of the support function,
  \[ f (s) = \mathrm{Tr} (T_s e_t) \leqslant\mathrm{Tr} (T_s e_s) = g (s), \qquad
     f (t) = g (t) . \]
  Therefore, $g - f$ attains a local minimum at $t$. Since $g$ is differentiable at $t$, we have
  \[ g' (t) - f' (t) = 0. \]
  On the other hand, using $T_s' = i [K, T_s]$ and $[T_t, e_t] = 0$, we obtain
\[
    f' (t) = \left. \frac{d \mathrm{Tr} (T_s e_t)}{d s} \right|_{s = t} =
    \mathrm{Tr} (T_s' e_t)  |_{s = t} = i \mathrm{Tr} ([K, T_t] e_t) = i \mathrm{Tr} (K [T_t, e_t]) = 0. \]
Therefore, we have
  \[ g' (t) = 0 \]
 for almost every $t \in (0, 1)$. Since $g$ is Lipschitz continuous on $[0,1]$, it is absolutely continuous. Hence
  \[ g (1) - g (0) = \int_0^1 g' (t) d t = 0. \]
Consequently, $g(1)=g(0)$, i.e.,
  \[ h (UTU^{\dag}) = h (T) . \]
  When $T = 0$, the conclusion is immediate.
  
  This completes the proof. \end{proof}

Combining Theorems \ref{thm1}, \ref{thm2}, and \ref{thm3}, we obtain the following result.
\begin{theorem}\label{thm4} Consider a finite-dimensional spectral triple with a unital representation, and assume that the Connes spectral distances are all finite.  The following six conditions are equivalent: 
\begin{enumerate} 
	\item[(1)] The spectral distance is unitarily invariant;
    \item[(2)] $h (UTU^{\dag}) = h (T)$ for all $T \in V$ and $U \in \mathcal{U} (\mathcal{A})$;
    \item[(3)] $UBU^{\dag} = B$ for all $U \in \mathcal{U} (\mathcal{A})$;
    \item[(4)] $L (UaU^{\dag}) = L (a)$ for every self-adjoint $a$ and unitary $U$;
    \item[(5)] For every pair of distinct states, every optimal element commutes with the corresponding state difference;
    \item[(6)] Every pair of distinct states admits at least one optimal element that commutes with the corresponding state difference. \end{enumerate}
\end{theorem}

\section{Unitary Invariance and Contractivity of the Lipschitz Norm}\label{sec4}

In this section, we investigate the relation between unitary invariance of the spectral distance and contractivity of the Lipschitz norm under various maps.

A \textit{positive map} is a linear map that sends positive semidefinite matrices to positive semidefinite matrices. A \textit{completely positive map} $\Phi$ is one for which each $\Phi
\otimes \mathrm{id}_{M_k}$ is positive. A \textit{bistochastic positive map} is a positive map that is both unital and trace-preserving.

A \textit{quantum channel} is a completely positive, trace-preserving complex-linear map; if it is also unital, it is called a \textit{unital quantum channel}.
Every finite-dimensional quantum channel admits a representation of the form
\begin{equation}
\Phi (\rho) = \sum_{i = 1}^m K_i \rho K_i^{\dagger},
\end{equation}
where $K_i$ are called Kraus operators and satisfy
\[ \sum_{i = 1}^m K_i^{\dagger} K_i = \mathbb{I}. \]
This representation is called the \textit{Kraus representation} or operator-sum representation.

For a self-adjointness-preserving linear map $\Phi$, denote its adjoint with respect to the trace pairing by $\Phi^{\dag}$ (for self-adjoint matrices $T$ and $a$):
\begin{equation}
	\mathrm{Tr} (T \Phi (a)) = \mathrm{Tr} (\Phi^{\dag} (T) a) .
	\end{equation}
	
\begin{lemma}\label{lem6} \cite{Watrous2018} Let $\Phi : \mathbb{M}_n (\mathbb{C})
  \longrightarrow \mathbb{M}_n (\mathbb{C})$ be a bistochastic positive map, i.e., positive, unital, and trace-preserving. Then, for each self-adjoint matrix $a$, there exist probabilities $p_k$ and unitary matrices $U_k$ such that
  \begin{equation}
    \label{eq:majorization} \Phi (a) = \sum_k p_k U_k aU_k^{\dag} .
  \end{equation}
where the weights $p_k$ and unitary matrices $U_k$ may depend on $a$, \ $p_k \geqslant 0$, $\sum_k p_k = 1$.
\end{lemma}

In the above expression, if the same weights $p_k$ and unitary matrices $U_k$ can be chosen independently of $a$, then $\Phi$ is called a \textit{mixed-unitary map}, which is a special case of a bistochastic positive map.

For any self-adjoint matrix $X \in \mathbb{M}_n
(\mathbb{C})$, let its spectral decomposition be
\[ X = \sum_{j = 1}^r \lambda_j P_j, \]
where $\lambda_1, \ldots, \lambda_r$ are distinct eigenvalues, $P_1,
\ldots, P_r$ are the corresponding orthogonal spectral projections, satisfying $P_i P_j = \delta_{i j}
P_j$ and $\sum_{j = 1}^r P_j = \mathbb{I}_n$. Define the \textit{spectral pinching map} associated with $X$
\begin{equation}\label{ex}
E_X (a) = \sum_{j = 1}^r P_j aP_j .
\end{equation}

If $X=P$ is an nontrivial orthogonal projection, i.e., $P = P^{\dag} = P^2$, then the distinct eigenvalues of $P$ are $1$ and $0$, with corresponding spectral projections $P, \mathbb{I}_n -
P$. Then the above map becomes
\begin{equation}
	E_P (a) = PaP + (\mathbb{I}_n - P) a (\mathbb{I}_n - P) .
\end{equation}

$E_X$ preserves the matrix blocks within each eigenspace and removes the off-diagonal blocks between distinct eigenspaces. Thus, $E_X
(a)$ is block diagonal. In particular, if the self-adjoint matrix $X$ has $n$ distinct eigenvalues, or if $P_j$ are all rank-one projections, then $E_X
(a)$ is diagonal in an eigenbasis of $X$.

The expression \eqref{ex} is a Kraus representation, with Kraus operators $P_j$, and hence the map is completely positive and trace-preserving; it is also unital. Moreover, $E_X$ preserves self-adjointness. For every $a$, we have
\[ E_X (a)^{\dag} = E_X (a^{\dag}) . \]
\begin{lemma} For any self-adjoint matrix $X$, its spectral pinching map $E_X$ is a Hilbert-Schmidt orthogonal projection on $V$ with range
  \begin{equation}
    \label{eq:commspace} W_X = \{x \in V : [x, X] = 0\} .
  \end{equation}
\end{lemma}

\begin{proof} Since $E_X$ preserves self-adjointness and trace, $E_X (V) \subseteq V$.
  
By orthogonality of the spectral projections,
  \[ E_X^2 (a) = \sum_{i, j} P_i P_j aP_j P_i = \sum_j P_j aP_j = E_X (a) . \]
  Therefore, we have $E_X^2 = E_X$.
  
  For any $a, b \in V$, by cyclicity of the trace,
  \[\mathrm{Tr} (E_X (a) b) = \sum_j \mathrm{Tr} (P_j aP_j b) = \sum_j \mathrm{Tr} (aP_j bP_j) = \mathrm{Tr} (aE_X (b)) .\]
  Thus, $E_X$ is self-adjoint with respect to the Hilbert-Schmidt inner product. Together with $E_X^2 =
  E_X$, this implies that $E_X$ is an orthogonal projection on $V$.
  
  For any $a$, since $XP_j = P_j X = \lambda_j P_j$, we have
  \[ XE_X (a) = \sum_j \lambda_j P_j aP_j = E_X (a) X. \]
  Therefore, $[E_X (a), X] = 0$, and hence
\begin{equation}\label{exw}
	E_X (V) \subseteq W_X .
	\end{equation}

Conversely, take any $a \in W_X$, i.e., $[a, X] = 0$.
  
  For every $i \neq j$, we have
  \[ 0 = P_i  [a, X] P_j = (\lambda_j - \lambda_i) P_i aP_j . \]
  Since $\lambda_i \neq \lambda_j$, we obtain
  \[ P_i aP_j = 0, \qquad i \neq j. \]
  Therefore,
\begin{equation}\label{aexa}
	a = \left( \sum_i P_i \right) a \left( \sum_j P_j \right) = \sum_{i, j} P_i aP_j = \sum_j P_j aP_j = E_X (a) .
\end{equation}
  Thus, $a \in E_X (V)$, and hence
\begin{equation}\label{wxe}
 W_X \subseteq E_X (V) .
\end{equation}
  Combining the two results \eqref{exw} and \eqref{wxe} gives
  \[ E_X (V) = W_X = \{x \in V : [x, X] = 0\} . \]
Thus, $E_X$ is the Hilbert-Schmidt orthogonal projection from $V$ onto $W_X$.
\end{proof}

In particular, for any $T \in W_X$, we have the following useful relation
\begin{equation}\label{texa}
 \mathrm{Tr} (TE_X (a)) = \mathrm{Tr} (E_X (T) a)
   = \mathrm{Tr} (Ta) .  
   \end{equation}

The spectral pinching map $E_X$ also admits a representation as a finite average of unitary conjugations. Define
\[ \zeta = e^{2 \pi i / r}, \qquad W = \sum_{j = 1}^r \zeta^{j - 1} P_j . \]
By orthogonality and completeness of the spectral projections, we have
\[ WW^{\dag} = W^{\dag} W = \sum_{j = 1}^r P_j = \mathbb{I}_n. \]
Hence $W$ is unitary.
Moreover, we have
\[
  \frac{1}{r}  \sum_{k = 0}^{r - 1} W^k a(W^{k})^\dag = \frac{1}{r}  \sum_{k =
  0}^{r - 1} \sum_{i, j = 1}^r \zeta^{k (i - j)} P_i aP_j = \sum_{i, j = 1}^r \left( \frac{1}{r}  \sum_{k = 0}^{r - 1} \zeta^{k (i
  - j)} \right) P_i aP_j .
\]
By the orthogonality relations of roots of unity,
\[ \frac{1}{r}  \sum_{k = 0}^{r - 1} \zeta^{k (i - j)} = \delta_{i j} . \]
Hence, we have
\begin{equation}\label{exww}
\frac{1}{r}  \sum_{k = 0}^{r - 1} W^k a(W^{k})^\dag =
  \sum_{j = 1}^r P_j aP_j = E_X (a) .
\end{equation}

\begin{theorem}\label{thm5} The spectral distance is unitarily invariant if and only if, for every pair of self-adjoint matrices $X$ and $a$, we have
  \begin{equation}
    \label{eq:global-pinch-contraction} L (E_X (a)) \leqslant L (a) .
  \end{equation}
\end{theorem}

\begin{proof} It suffices to consider $a \in V$. We prove the two directions separately.
  
  Assume that the spectral distance is unitarily invariant. By Theorem \ref{thm4},
  \begin{equation}
    \label{eq:pinch-L-unitary} L (UaU^{\dag}) = L (a), \qquad \forall a \in V,~
    U \in \mathcal{U} (\mathcal{A}) .
  \end{equation}
  Now take any self-adjoint matrix $X$. By the above formula \eqref{exww}, we have
  \begin{equation}
    \label{eq:pinch-unitary-average} E_X (a) = \frac{1}{r}  \sum_{k = 0}^{r -
    1} W^k a (W^k)^{\dag} .
  \end{equation}
  By the triangle inequality and unitary invariance of $L$, for any self-adjoint matrix $a$,
\[ L (E_X (a)) = L \left( \frac{1}{r}  \sum_{k = 0}^{r - 1} W^k a
    (W^k)^{\dag} \right) \leqslant\frac{1}{r}  \sum_{k = 0}^{r - 1} L (W^k a (W^k)^{\dag})
     = \frac{1}{r}  \sum_{k = 0}^{r - 1} L (a) = L (a) . \]

  Conversely, suppose that for all self-adjoint matrices $X$ and $a$, we have
  \begin{equation}
    \label{eq:pinch-contraction-assumption} L (E_X (a)) \leqslant L (a) .
  \end{equation}
  Take any $T \in V \setminus \{0\}$. There exists $a_T \in B$ such that
  \[ \mathrm{Tr} (Ta_T) = h (T) . \]
  Define
  \[ b_T = E_T (a_T) . \]
Since the spectral pinching map preserves self-adjointness and the trace, $b_T \in V$. By assumption \eqref{eq:pinch-contraction-assumption},
  \[ L (b_T) \leqslant L (a_T) \leqslant 1. \]
  Therefore, we have
  \[ b_T \in B. \]
  On the other hand, for any $a$, $E_T (a)$ commutes with $T$, so
  \begin{equation}
    \label{eq:pinch-commuting-optimizer} [T, b_T] = [T, E_T (a_T)] = 0.
  \end{equation}
  Moreover, by \eqref{texa}, we have
\[
    \mathrm{Tr} (Tb_T) = \mathrm{Tr} (TE_T (a_T)) = \mathrm{Tr} (Ta_T) = h (T) . \]
Thus, $b_T$ is also an optimal element associated with $T$ and commutes with $T$.
  
  In conclusion, for each $T \in V \setminus \{0\}$, there exists at least one $b_T \in
  B$ satisfying
  \begin{equation}
    \label{eq:pinch-commuting-selection} \mathrm{Tr} (Tb_T) = h (T), \qquad
    [T, b_T] = 0.
  \end{equation}
  By Theorem \ref{thm4}, the spectral distance is unitarily invariant.
  
  This completes the proof.
 \end{proof}

\begin{theorem} \label{thm6} The following conditions are equivalent:
\begin{enumerate}
	\item[(1)] For every self-adjoint $X$, the spectral pinching map $E_X$ is contractive with respect to $L$ on the self-adjoint part, i.e.,
    \[ L (E_X (a)) \leqslant L (a), \qquad \forall a = a^{\dag} . \]
    \item[(2)] For every rank-one orthogonal projection $P$,
    \[ E_P (a) = PaP + (\mathbb{I}_n - P) a (\mathbb{I}_n - P) \]
    is contractive with respect to $L$ on the self-adjoint part.  
    \item[(3)] Every mixed-unitary map
    \[ \Phi (a) = \sum_{j = 1}^m p_j U_j aU_j^{\dag}, \qquad p_j \geqslant 0, \quad
    \sum_{j = 1}^m p_j = 1, \]
    is contractive with respect to $L$ on the self-adjoint part.
\end{enumerate}
\end{theorem}

\begin{proof} It suffices first to discuss contractivity on $V$ and then extend it to all self-adjoint matrices by invariance under scalar translations.
  
  We prove the three implications separately.
  
Proof of $(1) \Longrightarrow (2)$. It suffices to take $X=P$.

Proof of $(2) \Longrightarrow (3)$.
Suppose that for every rank-one orthogonal projection $P$,
  \begin{equation}
    \label{eq:rank-one-assumption} L (E_P (a)) \leqslant L (a), \qquad \forall a =
    a^{\dag} .
  \end{equation}
  Take any $T \in V \setminus \{0\}$. 
  Since $T$ is self-adjoint, the spectral theorem provides an orthonormal basis $\{|v_1 \rangle,
  \ldots, |v_n \rangle \}$ such that
  \begin{equation}
    \label{eq:rank-one-T-decomposition} T = \sum_{j = 1}^n \lambda_j Q_j,
    \qquad Q_j = |v_j \rangle \langle v_j |.
  \end{equation}
  The eigenvalues $\lambda_j$ may be repeated, but each $Q_j$ is a rank-one orthogonal projection satisfying $Q_j Q_k = \delta_{j k} Q_j$ and $\sum_{j =
  1}^n Q_j = \mathbb{I}_n$.
  
  There exists $a_T \in B$ such that $\label{eq:rank-one-optimal-a} \mathrm{Tr}
  (Ta_T) = h (T)$. Define
  \begin{equation}
    \label{eq:rank-one-composition} b_T = E_{Q_n} \circ \cdots \circ E_{Q_2}
    \circ E_{Q_1} (a_T) .
  \end{equation}
  By assumption \eqref{eq:rank-one-assumption},
  \[ L (b_T) \leqslant L (a_T) \leqslant 1. \]
  Since each spectral pinching map preserves self-adjointness and the trace, $b_T \in V$. Hence,
  \begin{equation}
    \label{eq:rank-one-b-in-ball} b_T \in B.
  \end{equation}

  For any two rank-one projections $Q_i$ and $Q_j$, $i \neq j$, we have
  \[ Q_i Q_j = 0, \quad (\mathbb{I}_n - Q_i) (\mathbb{I}_n - Q_j) = \mathbb{I}_n - Q_i - Q_j. \]
  Therefore,
\[ E_{Q_j} (a) = Q_j aQ_j + (\mathbb{I}_n - Q_j) a (\mathbb{I}_n - Q_j),\]
and
\begin{align}
    E_{Q_i}\circ E_{Q_j} (a) & = Q_i E_{Q_j} (a) Q_i + (\mathbb{I}_n - Q_i) E_{Q_j} (a) 
    (\mathbb{I}_n - Q_i) \nonumber\\
    & = Q_i aQ_i + Q_j aQ_j + (\mathbb{I}_n - Q_i - Q_j) a (\mathbb{I}_n - Q_i - Q_j) . \nonumber
  \end{align}
Thus, applying $E_{Q_1}, \ldots, E_{Q_n}$ successively gives
\begin{equation}
    \label{eq:rank-one-full-diagonal} b_T = \sum_{j = 1}^n Q_j a_T Q_j .
  \end{equation}
Hence, $b_T$ is obtained by pinching $a_T$ in the eigenbasis of $T$, retaining only the diagonal part of $a_T$ in the orthonormal basis $\{|v_1 \rangle,\ldots, |v_n \rangle\}$. Therefore,
  \begin{equation}
    \label{eq:rank-one-b-commuting} [T, b_T] = 0.
  \end{equation}
  Similarly, since $T$ is already diagonal in the orthonormal basis $\{|v_1 \rangle,
  \ldots, |v_n \rangle\}$, we have
  \[ E_{Q_1} \circ \cdots \circ E_{Q_n} (T) = T. \]
  Since the spectral pinching map is self-adjoint with respect to the Hilbert-Schmidt inner product, we obtain
\[
    \mathrm{Tr} (Tb_T) = \mathrm{Tr} (TE_{Q_n} \circ \cdots \circ E_{Q_1}
    (a_T)) = \mathrm{Tr} (E_{Q_1} \circ \cdots \circ E_{Q_n} (T) a_T)  = \mathrm{Tr} (Ta_T) = h (T) . 
  \]
Combining \eqref{eq:rank-one-b-in-ball} with \eqref{eq:rank-one-b-commuting}, for every nonzero $T \in V$, there exists $b_T \in B$ satisfying
  \begin{equation}
    \label{eq:rank-one-commuting-optimizer} \mathrm{Tr}
    (Tb_T) = h (T), \qquad [T, b_T] = 0.
  \end{equation}
  By Theorem \ref{thm4}, we have
  \begin{equation}
    \label{eq:rank-one-L-invariance} L (UaU^{\dag}) = L (a), \qquad \forall a
    = a^{\dag},~ U \in \mathcal{U} (\mathcal{A}) .
  \end{equation}
  Now take an arbitrary mixed-unitary map
  \[ \Phi (a) = \sum_{j = 1}^m p_j U_j aU_j^{\dag}, \]
  where $p_j \geqslant 0, \sum_{j = 1}^m p_j = 1$. By the triangle inequality for $L$ and \eqref{eq:rank-one-L-invariance}, we have
\[
    L (\Phi (a)) = L \left( \sum_{j = 1}^m p_j U_j aU_j^{\dag} \right)
     \leqslant\sum_{j = 1}^m p_j L (U_j aU_j^{\dag}) = \sum_{j = 1}^m p_j L (a) = L (a) . 
  \]
Hence, all mixed-unitary maps contract $L$ for any self-adjoint element.

Proof of $(3) \Longrightarrow (1)$.  

Take an arbitrary self-adjoint matrix $X$ and let the corresponding spectral pinching map be
  \[ E_X (a) = \sum_{j = 1}^r P_j aP_j = \frac{1}{r}  \sum_{k = 0}^{r - 1} W^k
     a (W^{k})^\dag . \]
  where $W$ is unitary. Thus, the spectral pinching $E_X$ is a mixed-unitary map, with all weights equal to $1 / r$.
By condition $(3)$, for every self-adjoint matrix $a$, we have
  \[ L (E_X (a)) \leqslant L (a) . \]

  This completes the proof. 
\end{proof}

\begin{theorem} \label{thm7} The following conditions are equivalent:
\begin{enumerate}
	\item[(1)] Every bistochastic positive map is contractive with respect to $L$ on the self-adjoint part;
    \item[(2)] Every unital quantum channel is contractive with respect to $L$ on the self-adjoint part;
    \item[(3)] Every mixed-unitary map
    \[ a \longmapsto \sum_{j = 1}^m p_j U_j aU_j^{\dag}, \qquad p_j \geqslant 0,
       \quad \sum_{j = 1}^m p_j = 1, \]
    is contractive with respect to $L$ on the self-adjoint part. 
    \end{enumerate}
Here, contractivity means
  \[ L (\Phi (a)) \leqslant L (a), \qquad \forall a=a^\dagger \in \mathbb{M}_n
     (\mathbb{C}) . \]
\end{theorem}

\begin{proof}
Proof of $(1) \Longrightarrow (2)$.
  
  Suppose that every bistochastic positive map contracts $L$ for any self-adjoint element. Since unital quantum channels are also bistochastic positive maps, every unital quantum channel contracts $L$ for any self-adjoint element.
  
Proof of $(2) \Longrightarrow (3)$.

  Take any mixed-unitary map
  \begin{equation}
    \label{eq:mixed-unitary-map} \Phi (a) = \sum_{j = 1}^m p_j U_j
    aU_j^{\dag},
  \end{equation}
  where
  \[ p_j \geqslant 0, \qquad \sum_{j = 1}^m p_j = 1, \qquad U_j^{\dag} U_j = U_j
     U_j^{\dag} = \mathbb{I}_n . \]
We have
  \[ \Phi (\mathbb{I}) = \sum_{j = 1}^m p_j U_j U_j^{\dag} =\mathbb{I}. \]
  Define $K_j = \sqrt{p_j}  U_j$. Then
  \begin{equation}
    \label{eq:mixed-unitary-Kraus} \Phi (a) = \sum_{j = 1}^m K_j aK_j^{\dag} .
  \end{equation}
  and
\[ \sum_{j = 1}^m K_j^{\dag} K_j = \sum_{j = 1}^m p_j U_j^{\dag} U_j 
     = \sum_{j = 1}^m p_j \mathbb{I}_n  = \mathbb{I}_n . \]
Hence, by the Kraus representation, $\Phi$ is also a unital quantum channel.

Thus, by condition $(2)$, mixed-unitary maps contract $L$ for any self-adjoint element.

Proof of $(3) \Longrightarrow (1)$.
  
  Suppose that every mixed-unitary map contracts $L$ on the self-adjoint part.
  
  Take an arbitrary bistochastic positive map $\Phi : \mathbb{M}_n (\mathbb{C}) \longrightarrow \mathbb{M}_n
  (\mathbb{C})$. By Lemma \ref{lem6}, for any fixed self-adjoint matrix $a$, there exist finitely many unitary matrices $U_1, \ldots, U_N$ and nonnegative weights $p_1, \ldots, p_N$ satisfying $\sum_{\ell
  = 1}^N p_{\ell} = 1$ such that
  \begin{equation}
    \label{eq:bistochastic-pointwise-mixture} \Phi (a) = \sum_{\ell = 1}^N
    p_{\ell} U_{\ell} aU_{\ell}^{\dag} .
  \end{equation}
  Note that the unitary matrices and weights here may depend on the given matrix $a$.
  
Using this representation, for a given self-adjoint matrix $a$, define the mixed-unitary map
  \[ \Psi_a (x) = \sum_{\ell = 1}^N p_{\ell} U_{\ell} xU_{\ell}^{\dag} . \]
  Then
  \[ \Psi_a (a) = \Phi (a) . \]
  By condition $(3)$, every mixed-unitary map contracts $L$ on the self-adjoint part.
Thus, $L (\Psi_a (x)) \leqslant L (x)$, and hence
  \[ L (\Phi (a)) = L (\Psi_a (a)) \leqslant L (a) . \]
  Since $a$ is an arbitrary self-adjoint matrix, the above inequality holds for all self-adjoint elements $a \in \mathbb{M}_n
  (\mathbb{C})$. Hence every bistochastic positive map contracts $L$ for any self-adjoint element.
  
  This completes the proof.
\end{proof}

\begin{lemma}\label{Lem8} If a linear map $\Phi : \mathbb{M}_n (\mathbb{C}) \to \mathbb{M}_n (\mathbb{C})$ is unital and preserves self-adjointness, then
  \begin{equation}
    \label{eq:mapdual} L (\Phi (a)) \leqslant L (a)  \quad (a = a^{\dag}) \quad
    \Longleftrightarrow \quad h (\Phi^{\dag} (T)) \leqslant h (T)  \quad (T \in V),
  \end{equation}
  where $\Phi^{\dag}$ is the adjoint of $\Phi$ with respect to the Hilbert-Schmidt inner product.
\end{lemma}

\begin{proof} Since $\Phi$ preserves self-adjointness, so does $\Phi^{\dag}$. Moreover, since $\Phi (\mathbb{I}_n) = \mathbb{I}_n$, for any $T \in V$,
  \[ \mathrm{Tr} (\Phi^{\dag} (T)) = \mathrm{Tr} (T \Phi (\mathbb{I}_n)) = \mathrm{Tr}
     (T) = 0. \]
  Therefore, $\Phi^{\dag} (V) \subseteq V$.
  
  By the duality between $L$ and $h$, we have
  \[ h (T) = \max_{\substack{a = a^{\dag}\\ L (a) \leqslant 1}} \mathrm{Tr} (Ta),
     \qquad T \in V, \]
  and
  \[ L (a) = \max_{\substack{T \in V \\ h (T) \leqslant 1}} \mathrm{Tr} (Ta),
     \qquad a = a^{\dag} . \]
  First, assume that $L (\Phi (a)) \leqslant L (a)$ holds for every self-adjoint matrix $a$. Then, for any $T \in V$,
\begin{align*}
    h (\Phi^{\dag} (T)) & = \max_{\substack{a = a^{\dag}\\ L (a) \leqslant 1}}
    \mathrm{Tr} (\Phi^{\dag} (T) a) = \max_{\substack{a = a^{\dag}\\ L (a) \leqslant 1}} \mathrm{Tr} (T \Phi
    (a))\\
    & \leqslant \max_{\substack{\Phi (a) = \Phi (a)^{\dag}\\ L (\Phi (a))
    \leqslant 1}} \mathrm{Tr} (T \Phi (a)) = \max_{\substack{b = b^{\dag}\\ L (b) \leqslant 1}} \mathrm{Tr} (Tb) = h (T) .
  \end{align*}
  
  Conversely, suppose that $h (\Phi^{\dag} (T)) \leqslant h (T)$ holds for every $T \in V$. Then, for any self-adjoint matrix $a$,
\begin{align*}
    L (\Phi (a)) & = \max_{\substack{T \in V \\ h (T) \leqslant 1}} \mathrm{Tr} (T
    \Phi (a)) = \max_{\substack{T \in V \\ h (T) \leqslant 1}} \mathrm{Tr} (\Phi^{\dag}
    (T) a)\\
    & \leqslant \max_{\substack{\Phi^{\dag} (T) \in V \\ h (\Phi^{\dag} (T))
    \leqslant 1}} \mathrm{Tr} (\Phi^{\dag} (T) a) = \max_{\substack{S \in V \\ h (S) \leqslant 1}} \mathrm{Tr} (Sa) = L (a) .
  \end{align*}
  
  Thus, the two contractivity conditions are equivalent.
\end{proof}

Since the adjoint of a unital quantum channel is again a unital quantum channel, Lemma \ref{Lem8} directly yields the following result.

\begin{theorem}
	\label{thm8}
	The Lipschitz seminorm $L$ is contractive under
	every unital quantum channel if and only if the
	spectral distance $d$ is contractive under every
	unital quantum channel, i.e.,
	\[
	d(\Lambda(\rho),\Lambda(\sigma))
	\leqslant d(\rho,\sigma)
	\]
	for every unital quantum channel $\Lambda$
	and every pair of states $\rho,\sigma$.
\end{theorem}

Combining Theorems \ref{thm5}, \ref{thm6},  \ref{thm7}, and \ref{thm8} yields the following result.

\begin{theorem} \label{thm9} Consider a finite-dimensional spectral triple with a unital representation, and assume that the Connes spectral distances are all finite. The following conditions are equivalent: 
\begin{enumerate}
	\item[(1)] For every self-adjoint $X$, the spectral pinching map $E_X$ is contractive with respect to $L$ on the self-adjoint part;   
    \item[(2)] For every rank-one projection $P$, $E_P$ is contractive with respect to $L$ on the self-adjoint part;
    \item[(3)] Every bistochastic positive map is contractive with respect to $L$ on the self-adjoint part;
    \item[(4)] Every unital quantum channel is contractive with respect to $L$ on the self-adjoint part;
    \item[(5)] Every mixed-unitary map $a \mapsto \sum_j p_j U_j aU_j^{\dag}$ is contractive with respect to $L$ on the self-adjoint part;
    \item[(6)] Every unital quantum channel $\Lambda$ satisfies $d (\Lambda
    (\rho), \Lambda (\sigma)) \leqslant d (\rho, \sigma)$;
    \item[(7)] Every optimal element for every state pair commutes with its state difference.
\end{enumerate}
\end{theorem}

\section{Main Theorem}\label{sec5}

Condition (7) of Theorem \ref{thm9} is identical to condition (5) of Theorem \ref{thm4}. Therefore, Theorems \ref{thm4}, \ref{thm9}
can be combined to yield the following main theorem.

\begin{theorem} \label{thm10} Consider a finite-dimensional spectral triple with a unital representation, and assume that the Connes spectral distances are all finite. The following conditions are equivalent: 
\begin{enumerate}
\item[(1)] The spectral distance is unitarily invariant;
\item[(2)] $h (UTU^{\dag}) = h (T)$ for all $T \in V$ and $U \in \mathcal{U} (\mathcal{A})$;
\item[(3)] $UBU^{\dag} = B$ for all $U \in \mathcal{U} (\mathcal{A})$;
\item[(4)] $L (UaU^{\dag}) = L (a)$ for every self-adjoint element $a$ and unitary matrix $U$;
\item[(5)] For every self-adjoint $X$, the spectral pinching map $E_X$ is contractive with respect to $L$ on the self-adjoint part;
\item[(6)] For every rank-one projection $P$, $E_P$ is contractive with respect to $L$ on the self-adjoint part;
\item[(7)] Every bistochastic positive map is contractive with respect to $L$ on the self-adjoint part;
\item[(8)] Every unital quantum channel is contractive with respect to $L$ on the self-adjoint part;
\item[(9)] Every mixed-unitary map $a \mapsto \sum_j p_j U_j aU_j^{\dag}$ is contractive with respect to $L$ on the self-adjoint part;
\item[(10)] Every unital quantum channel $\Lambda$ satisfies $d (\Lambda
    (\rho), \Lambda (\sigma)) \leqslant d (\rho, \sigma)$;
\item[(11)] Every optimal element for every state pair commutes with its state difference;
\item[(12)] Every state pair admits at least one optimal element commuting with its state difference.
\end{enumerate}
\end{theorem}

The above results reveal a natural connection between the unitary invariance of spectral distances, the existence of commuting optimal elements, the contractivity of Lipschitz seminorms, and the contractivity of spectral distances under appropriate classes of quantum channels.

From a physical perspective, unitary invariance can be regarded as a natural requirement motivated by quantum mechanics, since unitary transformations preserve the fundamental structure of quantum systems. A distance intended to quantify the relationship between quantum states should therefore, under suitable circumstances, remain invariant under simultaneous unitary transformations of the states.

From a geometric perspective, both the unitary invariance of spectral distances and the existence of commuting optimal elements reflect the intrinsic geometric structure encoded by a spectral triple. In particular, the existence of commuting optimal elements reveals a compatibility between 
the algebraic structure of state differences and the geometric structure induced by the Dirac operator.

On the other hand, the contractivity of the Lipschitz seminorm imposes constraints on the commutator structure determined by the Dirac operator and is therefore directly related to the metric geometry of the spectral triple. Through the duality between Lipschitz seminorms and spectral distances, such contractivity properties on the algebra of observables can be translated into corresponding contractivity properties of the state-space metric under the corresponding quantum channels.

These results thus establish a mathematical bridge between the physical symmetries and information-theoretic properties of quantum systems and the intrinsic geometry of spectral triples. 
These results provide mathematical criteria for
constructing spectral triples whose induced
metric structures possess physically desirable
symmetry and contractivity properties, thereby
facilitating the noncommutative geometric
description of quantum systems.

\begin{proposition}
	Assume that the spectral distance is unitarily invariant. For any pair of
	distinct states $\rho$ and $\sigma$, let
	\[ \Delta = \rho - \sigma = \sum_{j = 1}^r \lambda_j P_j \]
	be the spectral decomposition of the state difference, where $\lambda_1,
	\ldots, \lambda_r$ are the distinct eigenvalues of $\Delta$ and $P_1,
	\ldots, P_r$ are the corresponding spectral projections. Then there exists a
	Hermitian optimal element of the form
	\begin{equation}
		\label{eq:functional-optimal} a_{\ast} = f (\Delta) = \sum_{j = 1}^r f(\lambda_j)
		P_j,
	\end{equation}
	where $f$ is a real-valued function on the finite spectrum of $\Delta$.
\end{proposition}

\begin{proof}
	By the unitary invariance of the spectral distance, there exists a Hermitian optimal element $a_0$ satisfying
	\[ [\Delta, a_0] = 0, \qquad L (a_0) = 1, \qquad \mathrm{Tr} (\Delta a_0) =
	d_D (\rho, \sigma) . \]
	Let $m_j = \mathrm{rank} (P_j)$. Since $\Delta$ and $a_0$ are commuting
	Hermitian matrices, with respect to a suitable common eigenbasis, they can
	be written in the block-diagonal form
	\[ \Delta = \left(\begin{array}{cccc}
		\lambda_1 \mathbb{I}_{m_1} &  &  & \\
		& \lambda_2 \mathbb{I}_{m_2} &  & \\
		&  & \ddots & \\
		&  &  & \lambda_r \mathbb{I}_{m_r}
	\end{array}\right), \qquad a_0 = \left(\begin{array}{cccc}
		A_1 &  &  & \\
		& A_2 &  & \\
		&  & \ddots & \\
		&  &  & A_r
	\end{array}\right), \]
	where
	\[ A_j = \mathrm{diag} (a_{j 1}, \ldots, a_{jm_j}), \qquad a_{j k} \in
	\mathbb{R}. \]
	Define
	\[ c_j = \frac{\mathrm{Tr} (A_j)}{m_j}, \qquad j = 1, \ldots, r, \]
	and construct the block-diagonal matrix
	\[ a_{\ast} = \left(\begin{array}{cccc}
		c_1 \mathbb{I}_{m_1} &  &  & \\
		& c_2 \mathbb{I}_{m_2} &  & \\
		&  & \ddots & \\
		&  &  & c_r \mathbb{I}_{m_r}
	\end{array}\right) . \]
Obviously, $a_{\ast}$ is Hermitian. Moreover,
\[ \mathrm{Tr} (\Delta a_{\ast}) = \sum_{j = 1}^r m_j \lambda_j c_j = \sum_{j = 1}^r \lambda_j \mathrm{Tr} (A_j) = \mathrm{Tr} (\Delta a_0) = d_D (\rho, \sigma) .
	\]
	
	Thus, it remains to show that $L (a_{\ast}) \leqslant 1$.
	For each $j$, let $S_j$ be the cyclic permutation matrix on
	$\mathbb{C}^{m_j}$, defined by
	\[ S_j e_k = e_{k + 1}, \qquad 1 \leqslant k < m_j, \qquad S_j e_{m_j} = e_1, \]
	where $\{e_1, \ldots, e_{m_j} \}$ is the standard orthonormal basis of
	$\mathbb{C}^{m_j}$. Since $A_j$ is diagonal, each of its diagonal
	entries appears exactly once in every diagonal
	position under the $m_j$ cyclic permutations.
	Hence,
	\[ \frac{1}{m_j}  \sum_{k = 0}^{m_j - 1} S_j^k A_j (S_j^{\dagger})^k =
	\frac{\mathrm{Tr} (A_j)}{m_j} \mathbb{I}_{m_j} = c_j \mathbb{I}_{m_j} . \]
	Define the block-diagonal unitary matrix
	\[ U = \mathrm{diag} (S_1, S_2, \ldots, S_r), \]
	and let
$ N = \mathrm{lcm} (m_1, m_2, \ldots, m_r) $
	be the least common multiple of the block sizes.
	Since $N$ is a multiple of each $m_j$ and $S_j^{m_j} = \mathbb{I}_{m_j}$, we obtain
	\[ \frac{1}{N}  \sum_{k = 0}^{N - 1} S_j^k A_j (S_j^{\dagger})^k = c_j
	\mathbb{I}_{m_j} . \]
	Consequently,
	\[ a_{\ast} = \frac{1}{N}  \sum_{k = 0}^{N - 1} U^k a_0 (U^{\dagger})^k . \]
	By the triangle inequality and the unitary invariance of $L$, it follows
	that
\[ L (a_{\ast}) \leqslant \frac{1}{N}  \sum_{k = 0}^{N - 1} L (U^k a_0
		(U^{\dagger})^k) = \frac{1}{N}  \sum_{k = 0}^{N - 1} L (a_0) = L (a_0) = 1.
	\]
	Therefore, $a_{\ast}$ is a Hermitian optimal element.
	
	In the
	original matrix representation, it takes the form
	\[ a_{\ast} = \sum_{j = 1}^r c_j P_j . \]
	Defining the real-valued function $f$ on the spectrum of $\Delta$ by
	\[ f (\lambda_j) = c_j, \qquad j = 1, \ldots, r, \]
	we conclude that
	\[ a_{\ast} = f (\Delta) = \sum_{j = 1}^r f (\lambda_j) P_j . \]
	This completes the proof.
\end{proof}

One of the simplest choices for the optimal element is
\[
a_{\ast}=f(\Delta)=t\Delta,
\qquad t>0.
\]
We will see in Section \ref{sec7} that if such an
optimal element exists for every nonzero state
difference $\Delta$, then the spectral distance is
proportional to the Hilbert-Schmidt distance.

Another simple choice is
\[
a_{\ast}=f(\Delta)
=c\,\mathrm{sgn}(\Delta)
=c\sum_{\lambda_j\neq 0}
\frac{\lambda_j}{|\lambda_j|}P_j,
\qquad c>0.
\]
We will see in Section \ref{sec8} that if such an
optimal element exists for every nonzero state
difference $\Delta$, with a constant $c$ independent
of $\Delta$, then the spectral distance is
proportional to the quantum trace distance.

\section{Diagonalization of Optimal Elements}\label{sec6}

In general, one of the most important steps in computing the spectral distance is to find an optimal element, which typically requires determining an $n\times n$ matrix.
However, if the equivalent conditions of
Theorem \ref{thm10} hold, we need only consider
optimal elements that commute with their corresponding
state differences. Since both the state difference
$\Delta$ and the optimal element are Hermitian
matrices, they can be simultaneously diagonalized.
This greatly simplifies the computation
of the spectral distance.

\begin{theorem} \label{thm11} Suppose that the spectral distance is unitarily invariant and that the eigenvalues of the nonzero state difference $\Delta
  \in V$ are $\lambda_1 \geqslant \cdots \geqslant \lambda_n$. For every $x
  \in \mathcal{O} (\Delta)$, there exists a unitary matrix $U \in \mathcal{U} (\mathcal{A})$ such that
\begin{equation}
\Delta = U \mathrm{diag} (\lambda_1, \ldots, \lambda_n) U^{\dag}, \qquad x = U \mathrm{diag} (t_1, \ldots, t_n) U^{\dag}, \quad t_1 \geqslant \cdots
     \geqslant t_n .
\end{equation}
  and
\begin{equation}
    \label{eq:eigenopt}
      h (\Delta) = \max_{\substack{t \in H_0\\ \ell (t) = 1}}  \sum_{j =
      1}^n \lambda_j t_j = \max_{\substack{t \in H_0\\
      	t_1 \geqslant \cdots \geqslant t_n\\ \ell (t) =
      1}}  \sum_{j = 1}^n \lambda_j t_j,
\end{equation}
  where
\[ H_0 = \left\{ t \in \mathbb{R}^n : \sum_{j = 1}^n t_j = 0 \right\},
     \qquad \ell (t) = L (\mathrm{diag} \, t) . \]
     
Consequently, the original optimization problem over
the $(n^2-2)$-dimensional Lipschitz unit sphere in $V$
can be reduced to an optimization problem over
an $(n-2)$-dimensional norm unit sphere in the
traceless eigenvalue space.
\end{theorem}

\begin{proof} Since the spectral distance is unitarily invariant, Theorem \ref{thm10} implies that, for every $x \in \mathcal{O} (\Delta)$, $[x, \Delta] = 0$. Since both $x$ and $\Delta$ are self-adjoint matrices, they can be simultaneously diagonalized by a unitary matrix, i.e.,
  \[ \Delta = U \mathrm{diag} (\lambda_1, \ldots, \lambda_n) U^{\dag}, \qquad x = U \mathrm{diag} (t_1, \ldots, t_n) U^{\dag}, \]
  where $\lambda_1 \geqslant \cdots \geqslant \lambda_n$. In this case,
  \[ L (x) = L (\mathrm{diag} (t_1, \ldots, t_n)), \quad
     \mathrm{Tr} (\Delta x) = \mathrm{Tr}[\mathrm{diag} (\lambda_1,
     \ldots, \lambda_n) \mathrm{diag} (t_1, \ldots, t_n)], \]
  and all computations involve only the diagonal entries. Therefore, we need only analyze the case in which the state difference $\Delta$ and the optimal element $x$ are both diagonal matrices.
  
 Without loss of generality, assume that
  \[ \Delta = \mathrm{diag} (\lambda_1, \ldots, \lambda_n), \qquad x =
     \mathrm{diag} (t_1, \ldots, t_n) . \]
  First, we show that the eigenvalues can be arranged in the same order. If there exist $i < j$ such that $\lambda_i > \lambda_j$ and $t_i < t_j$, let $S_{ij}$ be the permutation matrix interchanging the $i$-th and $j$-th standard basis vectors, and define
  \[ y = S_{ij} \mathrm{diag} (t_1, \ldots, t_n) S_{ij}^{\dag} . \]
  Since $y$ and $x$ are unitarily equivalent, the unitary invariance of $L$ gives $L
  (y) = L (x) = 1$. Moreover, since $y \in V$, we have $y \in B$.
  
  However,
\[ \mathrm{Tr} (\Delta y) - \mathrm{Tr} (\Delta x) = \lambda_i t_j + \lambda_j t_i - \lambda_i t_i - \lambda_j t_j = (\lambda_i - \lambda_j)  (t_j - t_i) > 0,
  \]
or $\mathrm{Tr} (\Delta y) > \mathrm{Tr} (\Delta x)$.
  This contradicts $x \in \mathcal{O} (\Delta)$.
  
  Therefore,
  \[ \lambda_i > \lambda_j \quad \Longrightarrow \quad t_i \geqslant t_j . \]
When $\lambda_i = \lambda_j$, the eigenvectors can be reordered within the corresponding common eigenspace without changing the diagonal form of $\Delta$. Thus, we can ensure that $\lambda_1 \geqslant
  \cdots \geqslant \lambda_n, t_1 \geqslant \cdots \geqslant t_n$.
  
  In the diagonal case, the spectral distance associated with the state difference $\Delta = \mathrm{diag} (\lambda_1, \ldots,
  \lambda_n)$ is
  \[ h (\Delta) = \max_{x \in \partial B} \mathrm{Tr} (\Delta x), \]
  where the condition that the diagonal matrix $x =\mathrm{diag} (t_1, \ldots,
  t_n)$ belong to $\partial B = \{x \in V : L (x) = 1\}$ is equivalent to
  \[ t = (t_1, \ldots, t_n) \in H_0 = \left\{ t \in \mathbb{R}^n : \sum_{j =
     1}^n t_j = 0 \right\}, \qquad \ell (t) = L (\mathrm{diag} \,
     t) = 1. \]
  Therefore,
  \[ h (\Delta) = \max_{x \in \partial B} \mathrm{Tr} (\mathrm{diag}
       (\lambda_1, \ldots, \lambda_n)\mathrm{diag}(t_1,
       \ldots, t_n)) = \max_{\substack{t \in H_0\\ \ell (t) = 1}}  \sum_{j = 1}^n
       \lambda_j t_j = \max_{\substack{t \in H_0\\ t_1 \geqslant \cdots \geqslant t_n\\ \ell (t) =
       1}}  \sum_{j = 1}^n \lambda_j t_j . \]
  Finally, since
  \[ \dim_{\mathbb{R}} V = n^2 - 1, \qquad \dim_{\mathbb{R}} H_0 = n - 1, \]
  and under the constraint $\ell (t) = 1$, the original optimization problem over
  the $(n^2-2)$-dimensional Lipschitz unit sphere in $V$
  can be reduced to an optimization problem over
  an $(n-2)$-dimensional norm unit sphere in the
  traceless eigenvalue space.
\end{proof}

In quantum information theory, the quantum trace distance and Hilbert-Schmidt distance are two commonly used unitarily invariant distance measures. In the following sections, we investigate these two cases separately.

\section{Proportional Optimal Elements and the Hilbert-Schmidt Distance}\label{sec7}

A particularly simple sufficient condition for an optimal element to commute with the state difference is that the optimal element is a scalar multiple of the state difference. We now investigate the relationship among this proportionality condition, the Lipschitz norm, and the associated Connes spectral distance.

Define the radial projection by
\begin{equation}
  \label{eq:radproj} R_T (x) = \frac{\mathrm{Tr} (Tx)}{\mathrm{Tr} (T^2)} T = \frac{\langle T, x \rangle}{\| T
  \|_2} \cdot \frac{T}{\| T \|_2},
\end{equation}
$R_T$ is the orthogonal projection onto $\mathbb{R}T$.

\begin{theorem} \label{thm12} For $\Delta \ne 0$, the following conditions are equivalent:
\begin{enumerate}
	\item[(1)] $h (\Delta) L (\Delta) = \mathrm{Tr} (\Delta^2)$;
    \item[(2)] $L (R_{\Delta} (a)) \leqslant L (a)$ holds for every self-adjoint $a$;
    \item[(3)] The traceless element $a_{\ast} = \Delta / L (\Delta)$ is optimal.
\end{enumerate}
\end{theorem}

\begin{proof} Since $\Delta \in V \setminus \{0\}$ and $L|_V$ is a norm, $L
  (\Delta) > 0$. By the dual norm inequality \eqref{hl},
  \[ | \mathrm{Tr} (\Delta a) | \leqslant h (\Delta) L (a) . \]
  In particular, taking $a = \Delta$ gives
  \begin{equation}
  	\mathrm{Tr} (\Delta^2) \leqslant h (\Delta) L (\Delta) . \label{trd} 
     \end{equation}
     
Proof of  $ (1) \Longrightarrow (2)$. Assume that
  \[ h (\Delta) L (\Delta) = \mathrm{Tr} (\Delta^2) . \]
  By the definition of the radial projection, for any self-adjoint matrix $a$,
  \[ L (R_{\Delta} (a)) = L \left( \frac{\mathrm{Tr} (\Delta
       a)}{\mathrm{Tr} (\Delta^2)} \Delta \right) = \frac{| \mathrm{Tr} (\Delta a) |}{\mathrm{Tr} (\Delta^2)} L
       (\Delta) \leqslant\frac{h (\Delta) L (a)}{\mathrm{Tr} (\Delta^2)} L (\Delta) = L (a) . \]
  Hence condition (2) holds.
  
Proof of   (2) $\Longrightarrow$ (3). Suppose that for every self-adjoint matrix $a$,
  \[ L (R_{\Delta} (a)) \leqslant L (a) . \]
  Take any optimal element $x \in \mathcal{O} (\Delta)$. Then
  \[ L (x) = 1, \qquad \mathrm{Tr} (\Delta x) = h (\Delta) . \]
  Therefore,
  \[ R_{\Delta} (x) = \frac{\mathrm{Tr} (\Delta x)}{\mathrm{Tr} (\Delta^2)}
     \Delta = \frac{h (\Delta)}{\mathrm{Tr} (\Delta^2)} \Delta . \]
  By the contractivity of the radial projection,
  \[ \frac{h (\Delta) L (\Delta)}{\mathrm{Tr} (\Delta^2)} = L (R_{\Delta} (x))
     \leqslant L (x) = 1. \]
  Combining this with the inequality \eqref{trd}, we obtain
  \[ h (\Delta) L (\Delta) = \mathrm{Tr} (\Delta^2) . \]
  Hence, an optimal element is given by
  \[ x = \frac{\Delta}{L (\Delta)} . \]
Obviously, $x \in V$, and
  \[ L (x) = 1, \qquad \mathrm{Tr} (\Delta x) = \frac{\mathrm{Tr}
     (\Delta^2)}{L (\Delta)} = h (\Delta) . \]
  Thus, $x$ is a traceless proportional optimal element, and condition (3) holds.
  
Proof of   (3) $\Longrightarrow$ (1). Assume that
  \[ a_{\ast} = \frac{\Delta}{L (\Delta)} \]
  is an optimal element. Then, by the definition of an optimal element,
  \[ h (\Delta) = \mathrm{Tr} (\Delta a_{\ast}) = \frac{\mathrm{Tr}
     (\Delta^2)}{L (\Delta)} . \]
  Therefore, we have
  \[ h (\Delta) L (\Delta) = \mathrm{Tr} (\Delta^2) . \]

This completes the proof.

\end{proof}

\begin{theorem}\label{thm13} For a nonzero state difference $\Delta \in V$, every traceless optimal element is of the form $t
  \Delta$ for some $t\in\mathbb{R}$ if and only if
  \begin{equation}
    \label{eq:strictrad} L (R_{\Delta} (a)) < L (a), \qquad \forall a \in V
    \setminus \mathbb{R} \Delta .
  \end{equation}
  In this case, the unique traceless optimal element is given by
  \begin{equation}
    \label{eq:radopt} a_{\ast} = \frac{\Delta}{L (\Delta)} .
  \end{equation}
\end{theorem}

\begin{proof}
$\Longrightarrow$: Assume that every traceless optimal element $x$ is of the form $x=t\Delta$. Since
\[ h (\Delta) = \mathrm{Tr} (\Delta x) = t \mathrm{Tr} (\Delta^2) >
0, \]
it follows that $t > 0$.
\begin{equation}\label{ltdx}
L(t\Delta)=tL(\Delta)=1 \Longrightarrow t=\frac{1}{L(\Delta)},\quad
x=\frac{\Delta}{L (\Delta)}.
\end{equation}
By Theorem \ref{thm12}, we have
  \[ h (\Delta) L (\Delta) = \mathrm{Tr} (\Delta^2), \qquad L (R_{\Delta} (a)) \leqslant L (a), \quad \forall a \in V. \]
  Suppose that there exists $a \in V \setminus \mathbb{R} \Delta$ such that
  \[ L (R_{\Delta} (a)) = L (a) . \]
  Then, by the definition of the radial projection,
  \[ L (a) =L (R_{\Delta} (a)) = \frac{L (\Delta)}{\mathrm{Tr} (\Delta^2)} | \mathrm{Tr} (\Delta
     a) | = \frac{1}{h (\Delta)} | \mathrm{Tr} (\Delta a) |, \]
and
  \[ | \mathrm{Tr} (\Delta a) | = h (\Delta) L (a) > 0. \]
  Let
  \[ b = \frac{\mathrm{sgn} (\mathrm{Tr} (\Delta a))}{L (a)} a. \]
  Then
  \[ L (b) = 1, \qquad \mathrm{Tr} (\Delta b) = h (\Delta) . \]
  Therefore, $b$ is a traceless optimal element. By assumption, $b \in \mathbb{R} \Delta$. Since $a$ is a nonzero real multiple of $b$, we have $a \in \mathbb{R}
  \Delta$, a contradiction.
  
  Hence, \eqref{eq:strictrad} holds.

$\Longleftarrow$: Assume that \eqref{eq:strictrad} holds.
  
  Since $R_{\Delta} (a) = a$ holds for every $a \in \mathbb{R} \Delta$, we have
  \[ L (R_{\Delta} (a)) \leqslant L (a), \qquad \forall a \in V. \]
  By Theorem \ref{thm12},
  \[ h (\Delta) L (\Delta) = \mathrm{Tr} (\Delta^2) . \]
  Take any traceless optimal element $a_{\ast}$. Then
  \[ L (a_{\ast}) = 1, \qquad \mathrm{Tr} (\Delta a_{\ast}) = h (\Delta) . \]
We have
  \[ L (R_{\Delta} (a_{\ast})) = \frac{L (\Delta)}{\mathrm{Tr} (\Delta^2)} |
     \mathrm{Tr} (\Delta a_{\ast}) | = \frac{L (\Delta) h
     (\Delta)}{\mathrm{Tr} (\Delta^2)} = 1 = L (a_{\ast}) . \]
  By strict contractivity \eqref{eq:strictrad}, we must have $a_{\ast} \in
  \mathbb{R} \Delta$.
  
  Finally, let $a_{\ast} = t \Delta$. 
From \eqref{ltdx}, we must have
\[ a_{\ast} = \frac{\Delta}{L (\Delta)} . \]
It is easy to see that this traceless optimal element is unique.  
\end{proof}

Theorems \ref{thm12}, \ref{thm13} show that
\[ L (R_{\Delta} (a)) \leqslant L (a)\quad \Longleftrightarrow\quad \frac{\Delta}{L (\Delta)}
   \in \mathcal{O} (\Delta) \]
whereas
\[ L (R_{\Delta} (a)) < L (a), \quad \forall a \in V \setminus \mathbb{R}
     \Delta \quad \Longleftrightarrow \quad \mathcal{O} (\Delta) = \left\{
     \frac{\Delta}{L (\Delta)} \right\} . \]

\begin{theorem}\label{thm14} The following three conditions are equivalent:
\begin{enumerate}
	\item[(1)] For every nonzero $T \in V$, the radial projection $R_T$ is contractive with respect to $L$, i.e.,
    \begin{equation}
      \label{eq:radial-HS-contraction} L (R_T x) \leqslant L (x), \qquad \forall x
      \in V.
    \end{equation}
    \item[(2)] There exists a constant $\kappa > 0$ such that
    \begin{equation}
      \label{eq:radial-HS-norm} L (x) = \kappa \|x\|_2, \qquad \forall x \in
      V.
    \end{equation}
    \item[(3)] For every nonzero $T \in V$ and every $x\in V\setminus\mathbb RT$, we have
    \begin{equation}
      \label{eq:radial-HS-strict} L (R_T x) < L (x) .
    \end{equation}
  \end{enumerate}
\end{theorem}

\begin{proof} Proof of $(1) \Longrightarrow (2)$.
	
  Suppose that for every nonzero $T \in V$, the radial projection $R_T$ satisfies
  \[ L (R_T x) \leqslant L (x), \qquad \forall x \in V. \]
Let $u, v \in V$ be any two orthonormal vectors with respect to the Hilbert--Schmidt inner product, i.e., $\mathrm{Tr} (u^2) = 1$, $\mathrm{Tr} (v^2) = 1$, $\mathrm{Tr} (u v) = 0$. Define
  \[ \gamma (t) = \cos t \, u + \sin t \, v \in V,
     \qquad f (t) = L (\gamma (t)), \qquad t\in\mathbb{R} . \]
  Since
  \[ \| \gamma (t)\|_2 = 1, \qquad \mathrm{Tr} (\gamma (t) \gamma (t + s)) =
     \cos s, \]
  for $-\pi / 2 < s < \pi / 2$, we have
  \[ R_{\gamma (t)} \gamma (t + s) = \frac{\mathrm{Tr} (\gamma (t) \gamma (t +
     s))}{\mathrm{Tr} (\gamma (t)^2)} \gamma (t) = \cos s \,
     \gamma (t) . \]
  By the contractivity of the radial projections, $L (R_{\gamma (t)} \gamma (t + s)) \leqslant L
  (\gamma (t + s))$, and hence
  \[ \cos s \, f (t) \leqslant f (t + s) . \]
  Similarly, we obtain
  \[ \cos s \, f (t + s) \leqslant f (t) . \]
  Therefore,
  \begin{equation}
    \label{eq:radial-simple-bound} \cos s \, f (t) \leqslant f (t + s)
    \leqslant\frac{f (t)}{\cos s} .
  \end{equation}
Subtracting $f(t)$ from each term gives
  \[
  (\cos s-1)f(t)
  \leqslant f(t+s)-f(t)
  \leqslant
  \left(\frac{1}{\cos s}-1\right)f(t).
  \]
For $|s|\leqslant \pi/3$, we have $\cos s\geqslant 1/2$ and
  \[
  1-\cos s\leqslant \frac{s^2}{2},
  \qquad
  \frac{1}{\cos s}-1
  =\frac{1-\cos s}{\cos s}
  \leqslant s^2.
  \]
Therefore,
  \[
  -\frac{s^2}{2}f(t)
  \leqslant f(t+s)-f(t)
  \leqslant s^2f(t),
  \]
  and hence
  \[
  |f(t+s)-f(t)|\leqslant f(t)s^2.
  \]
For each fixed $t$, since $f(t)$ is a finite
  constant independent of $s$, we obtain
  \[
  \left|\frac{f(t+s)-f(t)}{s}\right|
  \leqslant f(t)|s|
  \longrightarrow0
  \qquad\text{as }s\to0.
  \]
Therefore, $f$ is differentiable at every
  $t\in\mathbb{R}$ and
  \[
  f'(t)=0,\qquad \forall t\in\mathbb{R}.
  \]

This shows that $f(t)=L(\gamma(t))$ is constant.
Since $u$ and $v$ are arbitrary orthonormal vectors,
$L$ is constant on every Hilbert--Schmidt unit circle
contained in a two-dimensional linear subspace of $V$.
Any two linearly independent elements of the
Hilbert--Schmidt unit sphere lie on such a unit circle.
For linearly dependent unit elements, their $L$-norms
coincide by the symmetry of $L$.
Consequently, $L$ is constant on the entire
Hilbert--Schmidt unit sphere
\[
S=\{x\in V:\|x\|_2=1\}.
\]
Denote this constant by $\kappa$.  
  Since $L$ is a norm, $\kappa > 0$. For any nonzero $x \in V$, we have
  \[ L (x) = \|x\|_2 L \left( \frac{x}{\|x\|_2} \right) = \kappa \|x\|_2 . \]

Proof of $(2) \Longrightarrow (3)$.
  
  Suppose that there exists a constant $\kappa > 0$ such that
  \[ L (x) = \kappa \|x\|_2, \qquad \forall x \in V. \]
  Take any $T \in V \setminus \{0\}$ and $x \in V \setminus \mathbb{R}T$. By the definition of the radial projection,
  \[ R_T x = \frac{\mathrm{Tr} (Tx)}{\mathrm{Tr} (T^2)} T \in \mathbb{R}T. \]
  On the other hand,
  \[
    \langle R_T x, x - R_T x \rangle =  \langle R_T x, x \rangle - \langle
    R_T x, R_T x \rangle =  \frac{\mathrm{Tr} (Tx)}{\mathrm{Tr} (T^2)}  \mathrm{Tr} (Tx) -
    \left( \frac{\mathrm{Tr} (Tx)}{\mathrm{Tr} (T^2)} \right)^2  \mathrm{Tr}
    (T^2)  =  0.  \]
  Hence $R_T x \perp (x - R_T x)$, so
  \[ x = R_T x + (x - R_T x) \]
gives an orthogonal decomposition of $x$. By the Pythagorean identity for the Hilbert-Schmidt norm,
  \begin{equation}
    \label{eq:radial-Pythagoras} \|x\|_2^2 = \|R_T x\|_2^2 + \|x - R_T x\|_2^2
    .
  \end{equation}
  Since $x \not\in \mathbb{R}T$, we have $x \neq R_T x$. Therefore,
  \[ x - R_T x \neq 0, \]
  Consequently, $\|x - R_T x\|_2^2 > 0$. By \eqref{eq:radial-Pythagoras}, we obtain
  \[ \|R_T x\|_2^2 < \|x\|_2^2 . \]
Using condition $(2)$, we have
\[
    L (R_T x) = \kappa \|R_T x\|_2  < \kappa \|x\|_2 = L (x) . \]

Proof of $(3) \Longrightarrow (1)$.
  
  Assume that for all
  \[ T \in V \setminus \{0\}, \qquad x \in V \setminus \mathbb{R}T, \]
  we have
  \[ L (R_T x) < L (x) . \]

Take any nonzero $T \in V$ and any $x \in V$.
If $x \in \mathbb{R}T$, by the definition of the radial projection, $R_T x = x$, and hence
  \[ L (R_T x) = L (x) . \]

If $x \not\in \mathbb{R}T$, by condition $(3)$, we immediately obtain
  \[ L (R_T x) < L (x) . \]
  Combining the two cases, we obtain, for every $x \in V$,
  \[ L (R_T x) \leqslant L (x) . \]

  This completes the proof.
\end{proof}

\begin{theorem}\label{thm15} The following two conditions are equivalent:
\begin{enumerate}
	\item[(1)] There exists a constant $\kappa > 0$ such that
    \begin{equation}
      \label{eq:HS-L-condition} L (x) = \kappa \|x\|_2, \qquad \forall x \in
      V.
    \end{equation}
    \item[(2)] There exists a constant $\kappa > 0$ such that, for any two density matrices $\rho, \sigma$,
    \begin{equation}
      \label{eq:HS-distance-condition} d (\rho, \sigma) = \kappa^{- 1}  \|
      \rho - \sigma \|_2 .
    \end{equation}
  \end{enumerate}
\end{theorem}

\begin{proof} First, suppose that there exists a constant $\kappa > 0$ such that $L (x) = \kappa \|x\|_2$, $\forall x
  \in V$. Then the Lipschitz unit ball is
  \begin{equation}
    \label{eq:HS-unit-ball} B = \left\{ x \in V : \|x\|_2 \leqslant
    \frac{1}{\kappa} \right\} .
  \end{equation}
  Take any $T \in V$. By the definition of the support function,
\[h (T) = \max_{x \in B} \mathrm{Tr} (Tx)  = \max_{\|x\|_2 \leqslant \frac{1}{\kappa} } \mathrm{Tr} (Tx) . 
  \]
By the Cauchy-Schwarz inequality for the Hilbert-Schmidt inner product, for every $x \in B$,
\[ \mathrm{Tr} (Tx) \leqslant| \mathrm{Tr} (Tx) | \leqslant\|T\|_2 \|x\|_2 \leqslant\frac{1}{\kappa} \|T\|_2 . 
  \]
  Therefore,
  \begin{equation}
    \label{eq:HS-support-upper} h (T) \leqslant\frac{1}{\kappa} \|T\|_2 .
  \end{equation}
  When $T \neq 0$, one can take the optimal element
  \begin{equation}
    \label{eq:HS-maximizer} x_T = \frac{T}{\kappa \|T\|_2} ,
  \end{equation}
and
  \[ \|x_T \|_2 = \frac{1}{\kappa}.\]
  Thus $x_T \in B$. Moreover,
\[ \mathrm{Tr} (Tx_T) = \mathrm{Tr} \left( T \frac{T}{\kappa \|T\|_2}
    \right) = \frac{\mathrm{Tr} (T^2)}{\kappa \|T\|_2} = \frac{1}{\kappa} \|T\|_2 . 
  \]
  Therefore,
  \[ h (T) = \frac{1}{\kappa} \|T\|_2 . \]
The same equality holds for $T=0$.
  
  Now consider arbitrary density matrices $\rho$ and $\sigma$, and let $\Delta = \rho -
  \sigma$. We obtain
  \[ d (\rho, \sigma) = h (\rho - \sigma) = \kappa^{- 1}  \| \rho - \sigma
     \|_2 . \]

  Conversely, suppose that there exists a constant $\kappa > 0$ such that for any two density matrices $\rho, \sigma$,
  \begin{equation}
    \label{eq:HS-distance-assumption} d (\rho, \sigma) = \kappa^{- 1}  \| \rho
    - \sigma \|_2 .
  \end{equation}
This is equivalent to
  \begin{equation}
    \label{eq:HS-support-recovered} h (T) = \kappa^{- 1} \|T\|_2, \qquad
    \forall T \in V.
  \end{equation}
 We only need to consider $T \neq 0$.
  
From \eqref{bh}, we have
\begin{equation}
    \label{eq:HS-ball-recovered} B = \left\{ x \in V : \mathrm{Tr} (Tx)
    \leqslant h (T), \forall T \in V \right\}  = \left\{ x \in V : \mathrm{Tr} (Tx) \leqslant
    \kappa^{- 1} \|T\|_2, \forall T \in V \right\} .
  \end{equation}
  Define the set
  \begin{equation}
    \label{eq:HS-ball-equality} B' = \{ x \in V : \|x\|_2 \leqslant\kappa^{- 1} \}
    .
  \end{equation}
  First, suppose that $x \in B'$. Then
  \[ \|x\|_2 \leqslant\kappa^{- 1} . \]
For every $T \in V$, by the Cauchy-Schwarz inequality, we have
\[ \mathrm{Tr} (Tx) \leqslant\|T\|_2 \|x\|_2 \leqslant\kappa^{- 1} \|T\|_2 . 
  \]
Thus, by \eqref{eq:HS-ball-recovered}, $x \in B$.
  
  Conversely, suppose that $x \in B$. Since \eqref{eq:HS-ball-recovered} holds for all $T \in V$, in particular, taking $T=x$ gives
\[
    \mathrm{Tr} (x^2) \leqslant\kappa^{- 1} \|x\|_2 . 
  \]
that is, $\|x\|_2 \leqslant\kappa^{- 1}$. Thus, $x \in B'$, and hence
  \[ B' = B = \{ x \in V : \|x\|_2 \leqslant\kappa^{- 1} \} . \]
Using \eqref{lxb}, we have
  \[ L (x) = \inf \{r > 0 : x \in rB\}  = \inf \left\{ r > 0 : \|x\|_2 \leqslant\frac{r}{\kappa} \right\}
    = \kappa \|x\|_2 . 
  \]
  
  This completes the proof.
\end{proof}

Combining the results of Theorems \ref{thm12}, \ref{thm13}, \ref{thm14}, and \ref{thm15}, we obtain the following equivalence theorem.

\begin{theorem} \label{thm16}
Consider a finite-dimensional spectral triple with a unital representation, and assume that the Connes spectral distances are all finite. The following conditions are equivalent:
\begin{enumerate}
	\item[(1)] Every pair of distinct states admits a proportional optimal element;
    \item[(2)] For every pair of distinct states, each traceless optimal element is of the form $t \Delta$;
    \item[(3)] For every nonzero $T \in V$, we have $h (T) L (T) = \mathrm{Tr}
(T^2)$;
    \item[(4)] For every nonzero $T \in V$, the radial projection $R_T$ is contractive with respect to $L$;
    \item[(5)] For every nonzero $T \in V$ and every $x\in V\setminus\mathbb RT$, we have $L
    (R_T x) < L (x)$;
    \item[(6)] There exists $\kappa > 0$ such that $L (x) = \kappa \|x\|_2$ holds for all $x
    \in V$;
    \item[(7)] There exists $\kappa > 0$ such that $d (\rho, \sigma) = \kappa^{- 1}  \|
    \rho - \sigma \|_2$ holds for all state pairs.
\end{enumerate}  
  When the above conditions hold, each pair of distinct states admits a unique traceless optimal element, given by $\Delta / (\kappa \| \Delta \|_2)$. 
\end{theorem}

This theorem shows that if every traceless optimal
element is proportional to the corresponding state
difference, then the spectral distance is proportional
to the Hilbert--Schmidt distance.

In particular, the resulting spectral distance is
unitarily invariant.

\begin{example}[Hilbert-Schmidt Distance Model] \label{ex:HS} Following a construction similar to that in Ref.~\cite{Lin5}, we construct a spectral triple whose induced spectral distance is the Hilbert--Schmidt distance. For $n \geqslant 2$, consider the matrix algebra and Hilbert space
  \[ \mathcal{A}= \mathbb{M}_n (\mathbb{C}), \qquad \mathcal{H}=\mathbb{C}^n \otimes
     \mathbb{C}^n . \]
  Define the unital faithful representation
$\pi (a) = a \otimes \mathbb{I}_n$, $ a \in \mathcal{A}$.
  Let $\{|j \rangle \}_{j = 1}^n$ be the standard orthonormal basis of $\mathbb{C}^n$ and define the maximally entangled vector
  \begin{equation}
    \label{eq:HS-omega} \Omega = \frac{1}{\sqrt{n}}  \sum_{j = 1}^n |j \rangle
    \otimes |j \rangle, \qquad P_{\Omega} = | \Omega \rangle \langle \Omega |
    .
  \end{equation}
  Define the Dirac operator
  \begin{equation}
    \label{eq:HS-dirac} D = \sqrt{n} P_{\Omega} = \sqrt{n} | \Omega \rangle
    \langle \Omega | .
  \end{equation}
  By the definition of the Lipschitz seminorm, for every self-adjoint matrix $a =
  a^{\dag}$,
  \begin{equation}
    \label{eq:HS-L-definition} L (a) = \|[D, \pi (a)]\|_{op} =
    \sqrt{n} \|[P_{\Omega}, \pi (a)]\|_{op} .
  \end{equation}
We have
  \[ \langle \Omega | \pi (a) | \Omega \rangle = \frac{1}{n}
     \sum_{i, j = 1}^n (\langle i| \otimes \langle i|) (a \otimes \mathbb{I}_n) (|j
     \rangle \otimes |j \rangle) = \frac{\mathrm{Tr} a}{n} . \]
Consider the orthogonal decomposition
  \begin{equation}
    \pi (a) | \Omega \rangle = \frac{\mathrm{Tr} a}{n} | \Omega
    \rangle + | v \rangle, \qquad \langle \Omega |v \rangle = 0.
  \end{equation}
Hence, we have
  \[ | v \rangle = \pi (a) | \Omega \rangle - \frac{\mathrm{Tr}
     a}{n} | \Omega \rangle, \]
  and
  \[ \|v\|^2 = \langle v|v \rangle = \langle \Omega | [\pi (a)]^2 | \Omega
     \rangle - \left( \frac{\mathrm{Tr} a}{n} \right)^2 = \frac{\mathrm{Tr}
     (a^2)}{n} - \left( \frac{\mathrm{Tr} a}{n} \right)^2 . \]
  Then
  \begin{equation}
    [P_{\Omega}, \pi (a)] = P_{\Omega} \pi (a) - \pi (a) P_{\Omega} = |
    \Omega \rangle \langle v | - | v \rangle \langle \Omega | .
  \end{equation}
  If $| v \rangle = 0$, the commutator vanishes; if $| v \rangle \ne
  0$, define the unit vector $| e \rangle = \frac{| v
  \rangle}{\|v\|}$.
With respect to the orthonormal basis
  $\{|\Omega\rangle,|e\rangle\}$ of the
  two-dimensional subspace
$  \mathcal{K}=\mathrm{span}\{|\Omega\rangle,|e\rangle\}$,
the restriction of the commutator to $\mathcal{K}$
  has the following matrix representation:
  \[ [P_{\Omega}, \pi (a)] = \|v\| (| \Omega \rangle \langle e | -
     | e \rangle \langle \Omega |) = \|v\| \left( \begin{array}{cc}
       0 & 1\\
       - 1 & 0
     \end{array} \right) . \]
  Hence
  \begin{equation}
    \| [P_{\Omega}, \pi (a)] \|_{op}^2 = \|v\|^2 = \frac{\mathrm{Tr}
    (a^2)}{n} - \left( \frac{\mathrm{Tr} a}{n} \right)^2 .
  \end{equation}
  Therefore,
\begin{align*}
    L (a) & = \sqrt{n} \|[P_{\Omega}, \pi (a)]\|_{op} =
    \sqrt{\mathrm{Tr} (a^2) - \frac{(\mathrm{Tr} (a))^2}{n}}\\
& = \sqrt{\mathrm{Tr} \left[ \left( a -
    \frac{\mathrm{Tr} (a)}{n} \mathbb{I}_n \right)^2 \right]} = \left\| a -
    \frac{\mathrm{Tr} (a)}{n} \mathbb{I}_n \right\|_2 .
\end{align*}
  Then, for any $x \in V$,
  \begin{equation}
    \label{eq:HS-L-restriction} L (x) = \|x\|_2 .
  \end{equation}
For any two states $\rho, \sigma$, the unique traceless optimal element is given by 
$$
a_*=\frac{\Delta}{\| \Delta \|_2}=\frac{\rho - \sigma}{\| \rho - \sigma \|_2},
$$ 
and the corresponding spectral distance is
  \[ d (\rho, \sigma)  =\mathrm{Tr}(\Delta a_*)= \| \rho - \sigma \|_2 . \]
\end{example}

\section{Contractivity under Quantum Channels and the Trace Distance}\label{sec8}
The quantum trace distance is one of the most
important distance measures in quantum information
theory. In this section, we investigate the
contractivity properties of spectral distances
proportional to the quantum trace distance.

\begin{theorem}\label{thm17} The following conditions are equivalent:
\begin{enumerate}
\item[(1)] For every unital completely positive map $\Phi$ and every self-adjoint matrix $a$, we have $L
    (\Phi (a)) \leqslant L (a)$;
\item[(2)] For every unital positive map $\Phi$ and every self-adjoint matrix $a$, we have $L (\Phi
    (a)) \leqslant L (a)$.
\end{enumerate}
\end{theorem}

\begin{proof} Since every completely positive map is positive, $(2) \Rightarrow (1)$ is immediate.
  
  We now prove $(1) \Rightarrow (2)$.
  
Let $\Phi : \mathbb{M}_n (\mathbb{C}) \to \mathbb{M}_n (\mathbb{C})$ be an arbitrary unital positive map, and let $a$ be a self-adjoint matrix. Let
  \[ m = \lambda_{\min} (a), \qquad M = \lambda_{\max} (a) . \]
  If $m = M$, then $a = m\mathbb{I}_n$. Since $\Phi$ is unital, $\Phi (a) = a$, so the conclusion holds.
  
  Now suppose that $m < M$. Using $m\mathbb{I}_n \leqslant a \leqslant M\mathbb{I}_n$ together with the positivity and unitality of $\Phi$, we obtain
  \[ m\mathbb{I}_n \leqslant\Phi (a) \leqslant M\mathbb{I}_n . \]
  Therefore, defining
  \[ a' = \frac{\Phi (a) - m\mathbb{I}_n}{M - m}, \]
  we obtain
  \[ 0 \leqslant a' \leqslant \mathbb{I}_n . \]
  Choose unit eigenvectors $|u_+
  \rangle , |u_- \rangle $ corresponding, respectively, to the largest and smallest eigenvalues of $a$, so that
  \[ a|u_+ \rangle  = M|u_+ \rangle , \qquad a|u_- \rangle  = m|u_- \rangle  .
  \]
  Define the linear map
  \begin{equation}
    \label{eq:positive-CP-simplified} \Psi (X) = \langle u_+ |X|u_+ \rangle a'
    + \langle u_- |X|u_- \rangle  (\mathbb{I}_n - a') .
  \end{equation}
  Since the vector states $X \mapsto \langle u_{\pm} |X|u_{\pm} \rangle$ are completely positive maps and $a', \mathbb{I}_n - a'$ are both positive semidefinite matrices, $\Psi$ is completely positive. Furthermore,
  \[ \Psi (\mathbb{I}_n) = a' + (\mathbb{I}_n - a') = \mathbb{I}_n, \]
  hence $\Psi$ is unital. Therefore, $\Psi$ is a unital completely positive map, and its action on $a$ satisfies
\[ \Psi (a) = Ma' + m (\mathbb{I}_n - a') = m\mathbb{I}_n + (M - m) a' = \Phi (a) . 
  \]
  By condition $(1)$,
  \[ L (\Phi (a)) = L (\Psi (a)) \leqslant L (a) . \]
  Since $\Phi$ and $a$ are arbitrary, condition $(2)$ holds.
  
  In conclusion,
$(1) \Longleftrightarrow (2) $.
\end{proof}

Recall that the adjoint of a quantum channel is a
unital completely positive map, and conversely,
the adjoint of a unital completely positive map
is a quantum channel.
Since completely positive maps preserve
self-adjointness, Lemma \ref{Lem8} immediately
yields the following equivalence.

\begin{theorem}\label{thm18} Every quantum channel $\Lambda$ satisfies $d (\Lambda (\rho), \Lambda (\sigma)) \leqslant d (\rho, \sigma)$ for all states $\rho,\sigma$ if and only if for every unital completely positive map $\Phi$ and every self-adjoint matrix $a$, we have $L
    (\Phi (a)) \leqslant L (a)$.
  \end{theorem}

\begin{lemma}\label{Lem9} Suppose that the spectral distance is contractive under every quantum channel, i.e.,
  \[ d (\Lambda (\rho), \Lambda (\sigma)) \leqslant d (\rho, \sigma), \]
  Then all pairs of orthogonal states have the same spectral distance.
  \end{lemma}

\begin{proof} Take any two pairs of orthogonal states $(\rho, \sigma)$ and $(\eta, \zeta)$, i.e.,
  \[ \rho \sigma = 0, \qquad \eta \zeta = 0. \]
Let $P$ be the support projection of $\rho$, and define the map
  \[ \Lambda (X) = \mathrm{Tr} (PX) \eta + \mathrm{Tr} [(\mathbb{I}_n - P) X] \zeta .
  \]
Since $P$ and $\mathbb{I}_n-P$ are orthogonal projections and $\eta, \zeta$ are density matrices, $\Lambda$ can be regarded as a quantum channel that performs a two-outcome projective measurement followed by state preparation.
  
Since $\rho \sigma = 0$, we have $\mathrm{Tr} (P \rho) = 1, \mathrm{Tr} (P
  \sigma) = 0$. Therefore, 
  \[ \Lambda (\rho) = \eta, \qquad \Lambda (\sigma) = \zeta . \]
  By assumption, we have
  \[ d (\eta, \zeta) = d (\Lambda (\rho), \Lambda (\sigma)) \leqslant d (\rho,
     \sigma) . \]
  Interchanging the roles of the two state pairs, we similarly obtain a quantum channel $\tilde{\Lambda}$ satisfying
  \[ \tilde{\Lambda} (\eta) = \rho, \qquad \tilde{\Lambda} (\zeta) = \sigma .
  \]
  Therefore,
  \[ d (\rho, \sigma) \leqslant d (\eta, \zeta) . \]
  Combining the two inequalities gives
  \[ d (\rho, \sigma) = d (\eta, \zeta) . \]
  Since the two pairs of orthogonal states are arbitrary, all pairs of orthogonal states have the same spectral distance.
\end{proof}

\begin{theorem}\label{thm19} Every quantum channel satisfies
$ d (\Lambda (\rho), \Lambda (\sigma)) \leqslant d (\rho, \sigma) $ if and only if
there exists $c > 0$ such that
$ h (T) = c \|T\|_1$, $\forall T \in V$.
\end{theorem}

\begin{proof}
$ \Longrightarrow $:
Take any $T \in V \setminus \{0\}$ and decompose it into its positive and negative parts:
  \[ T = T_+ - T_- . \]
  Since $\mathrm{Tr} (T) = 0$, we have
  \[ t := \mathrm{Tr} (T_+) = \mathrm{Tr} (T_-) = \frac{\|T\|_1}{2} > 0. \]
Define the states
  \[ \rho = \frac{T_+}{t}, \qquad \sigma = \frac{T_-}{t} . \]
  Then
  \[ \rho \sigma = 0, \qquad T = t (\rho - \sigma) . \]
  By Lemma \ref{Lem9}, all pairs of orthogonal states have the same spectral distance, denoted by $d
  (\rho, \sigma) = 2 c > 0$. Hence,
  \[ h (T) = t \, h (\rho - \sigma) = t \, d (\rho, \sigma) = 2 ct = c \|T\|_1 . \]
  When $T = 0$, the equality also holds.

 $ \Longleftarrow $:  
  By assumption, for any two states $\rho, \sigma$, we have
  \[ d (\rho, \sigma) = h (\rho - \sigma) = c \| \rho - \sigma \|_1 . \]
  Let
  \[ T = \rho - \sigma = T_+ - T_- . \]
Take any quantum channel $\Lambda$.  Since $\Lambda$ is positive and trace-preserving, the triangle inequality for the trace norm yields
  \[ \| \Lambda (T)\|_1 \leqslant\| \Lambda (T_+)\|_1 + \| \Lambda (T_-)\|_1 = \mathrm{Tr} (\Lambda (T_+)) + \mathrm{Tr} (\Lambda (T_-)) = \mathrm{Tr} (T_+) + \mathrm{Tr} (T_-) = \|T\|_1 . \]
  Therefore,
  \[ d (\Lambda (\rho), \Lambda (\sigma))  = c \| \Lambda (\rho -
       \sigma)\|_1 \leqslant c \| \rho - \sigma \|_1 = d (\rho, \sigma) . \]

This completes the proof.
\end{proof}

\begin{lemma}\label{Lem10} For any self-adjoint matrix $a$, we have
  \begin{equation}
    \label{eq:trace-diameter-duality} \sup_{\substack{T \in V \\\|T\|_1 \leqslant
    1}} \mathrm{Tr} (Ta) = \frac{\lambda_{\max} (a) - \lambda_{\min} (a)}{2} .
  \end{equation}
  
\end{lemma}

\begin{proof} Let
  \[ M = \lambda_{\max} (a), \qquad m = \lambda_{\min} (a) . \]
  Define the matrix
  \[ b = a - \frac{M + m}{2} \mathbb{I}_n, \]
  Then we have
  \[ \lambda_{\max} (b) = \frac{M - m}{2} = - \lambda_{\min} (b) . \]
  Since $T \in V$ satisfies $\mathrm{Tr} (T) = 0$, we have
  \[ \mathrm{Tr} (Ta) = \mathrm{Tr} (Tb) . \]
From Lemma \ref{Lem3}, we have
\[ | \mathrm{Tr} (Tb) | \leqslant\|T\|_1  \| b \|_{op} = \|T\|_1 \frac{M - m}{2} . 
  \]
Hence, if $\|T\|_1 \leqslant1$, we have
  \[ \mathrm{Tr} (Ta) \leqslant\frac{M - m}{2} . \]
  Let $ |u_+
  \rangle, |u_- \rangle$ be orthonormal eigenvectors corresponding, respectively, to the largest and smallest eigenvalues of $a$, respectively. Then an optimal element can be chosen as
  \[ T_0 = \frac{1}{2} (|u_+ \rangle \langle u_+ | - |u_- \rangle \langle u_-
     |) . \]
By construction, $T_0 \in V$, $\|T_0 \|_1 = 1$, and
  \[ \mathrm{Tr} (T_0 a) = \frac{M - m}{2} . \]
  Hence the conclusion follows. 
\end{proof}

\begin{theorem}	\label{thm20}
	The following conditions are equivalent:
	\begin{enumerate}
		\item[(1)] There exists a constant $c > 0$ such that
		\[ h (T) = c \|T\|_1, \qquad \forall T \in V. \]
		\item[(2)] There exists a constant $c > 0$ such that, for every
		self-adjoint matrix $a$,
		\begin{equation}
			\label{eq:diam} L (a) = \frac{\lambda_{\max} (a) - \lambda_{\min} (a)}{2
				c} .
		\end{equation}
		\item[(3)] There exists a constant $c > 0$ such that, for every pair of
		distinct states $\rho$ and $\sigma$, with
		\[ \Delta = \rho - \sigma = \sum_{j = 1}^r \lambda_j P_j, \]
		the Hermitian matrix
		\begin{equation}
			\label{eq:sign-optimal} a_{\ast} = c\, \mathrm{sgn} (\Delta) = c
			\sum_{\lambda_j \neq 0} \frac{\lambda_j}{| \lambda_j |} P_j
		\end{equation}
		is an optimal element.
	\end{enumerate}
	The constant $c$ is the same in all three conditions.
\end{theorem}

\begin{proof}
Proof of $(1) \Rightarrow (2)$. Assume that
	\[ h (T) = c \|T\|_1, \qquad \forall T \in V. \]
	By \eqref{ltrtx}, for every $a \in V$, we have
	\[ L (a) = \sup_{\substack{T \in V \\ h (T) \leqslant 1}} \mathrm{Tr} (Ta) .
	\]
	Substituting $h (T) = c \|T\|_1$ and applying Lemma \ref{Lem10}, we obtain
	\[ L (a) = \sup_{\substack{T \in V \\ c \|T\|_1 \leqslant 1}} \mathrm{Tr}
	(Ta) = \frac{1}{c} \sup_{\substack{T \in V \\\|T\|_1 \leqslant 1}}
	\mathrm{Tr} (Ta) = \frac{\lambda_{\max} (a) - \lambda_{\min} (a)}{2 c} .
	\]
	For any self-adjoint matrix $a$, let
	\[ a_0 = a - \frac{\mathrm{Tr} (a)}{n} \mathbb{I}_n \in V. \]
	Since both $L$ and the spectral diameter are invariant under scalar
	translations, we have
	\[ L (a) = L (a_0) = \frac{\lambda_{\max} (a_0) - \lambda_{\min} (a_0)}{2 c}
	= \frac{\lambda_{\max} (a) - \lambda_{\min} (a)}{2 c} . \]

Proof of $(2) \Longrightarrow (3)$. Suppose that \eqref{eq:diam}
	holds. For any pair of distinct states $\rho$ and $\sigma$, let
	\[ \Delta = \rho - \sigma = \sum_{j = 1}^r \lambda_j P_j . \]
	Consider the Hermitian matrix
	\[ a_{\ast} = c \hspace{0.17em} \mathrm{sgn} (\Delta) = c \sum_{\lambda_j
		\neq 0} \frac{\lambda_j}{| \lambda_j |} P_j . \]
	Since $\Delta \neq 0$ and $\mathrm{Tr} (\Delta) = 0$, $\Delta$ has both
	positive and negative eigenvalues. Therefore,
	\[ \lambda_{\max} (a_{\ast}) = c, \qquad \lambda_{\min} (a_{\ast}) = - c. \]
	It follows from \eqref{eq:diam} that
	\[ L (a_{\ast}) = \frac{c - (- c)}{2 c} = 1. \]
	On the other hand, for any self-adjoint matrix $a$ satisfying $L (a)
	\leqslant 1$, we have
	\[ \lambda_{\max} (a) - \lambda_{\min} (a) \leqslant 2 c. \]
	Define
	\[ \tilde{a} = a - \frac{\lambda_{\max} (a) + \lambda_{\min} (a)}{2} \mathbb{I}_n .
	\]
	Then
	\[ \| \tilde{a} \|_{op} = \frac{\lambda_{\max} (a) - \lambda_{\min}
		(a)}{2} \leqslant c. \]
	Since $\mathrm{Tr} (\Delta) = 0$, by Lemma \ref{Lem3}, we have
\[ \mathrm{Tr} (\Delta a) = \mathrm{Tr} (\Delta \tilde{a}) \leqslant \| \Delta \|_1 \| \tilde{a} \|_{op} \leqslant c \| \Delta \|_1 .
	\]
	Taking the supremum over all self-adjoint matrices satisfying $L (a)
	\leqslant 1$, we obtain
	\[ d_D (\rho, \sigma) \leqslant c \| \Delta \|_1 . \]
	Moreover, since
	\[ \Delta \hspace{0.17em} \mathrm{sgn} (\Delta) = \sum_{j = 1}^r | \lambda_j
	| P_j , \]
	we have
\[\mathrm{Tr} (\Delta a_{\ast}) = c \hspace{0.17em} \mathrm{Tr} (\Delta
		\, \mathrm{sgn} (\Delta)) = c \sum_{j = 1}^r | \lambda_j
		| = c \| \Delta \|_1 .
	\]
	Combining this equality with $L (a_{\ast}) = 1$ and the upper bound for the
	spectral distance, we conclude that
	\[ d_D (\rho, \sigma) = \mathrm{Tr} (\Delta a_{\ast}) = c \| \Delta \|_1 .
	\]
	Hence $a_{\ast} = c \hspace{0.17em} \mathrm{sgn} (\Delta)$ is a Hermitian
	optimal element.

Proof of $(3) \Longrightarrow (1)$. Suppose that there exists a
	constant $c > 0$ such that, for every pair of distinct states $\rho$ and
	$\sigma$, the Hermitian matrix
	\[ a_{\ast} = c \hspace{0.17em} \mathrm{sgn} (\Delta), \qquad \Delta = \rho
	- \sigma, \]
	is an optimal element.
We have
\[ h (\Delta) = d_D (\rho, \sigma) = \mathrm{Tr} (\Delta a_{\ast}) = c \, \mathrm{Tr} (\Delta \, \mathrm{sgn}
		(\Delta)) = c \| \Delta \|_1 .
	\]
	Now let $T \in V$ be nonzero. By Lemma \ref{lem:statediff}, there exist
	two distinct states $\rho$ and $\sigma$ and a constant $t > 0$ such that
	\[ T = t (\rho - \sigma) = t \Delta . \]
We have
	\[ h (T) = th (\Delta) = tc \| \Delta \|_1 = c \|T\|_1 . \]
	The same equality clearly holds for $T = 0$. Therefore,
	\[ h (T) = c \|T\|_1, \qquad \forall T \in V. \]
	This proves (1).
	
	Since the same constant $c$ is preserved in each implication, the proof is
	complete.
\end{proof}

Combining the results of Theorems \ref{thm17}, \ref{thm18}, \ref{thm19}, and \ref{thm20}, we obtain the following theorem.
\begin{theorem} \label{thm21} Consider a finite-dimensional spectral triple with a unital representation, and assume that the Connes spectral distances are all finite. The following conditions are equivalent:
\begin{enumerate} 
	\item[(1)] Every quantum channel $\Lambda$ satisfies $d (\Lambda (\rho), \Lambda
    (\sigma)) \leqslant d (\rho, \sigma)$ for all states $\rho,\sigma$;
    \item[(2)] For every unital completely positive map $\Phi$ and self-adjoint $a$, we have $L
    (\Phi (a)) \leqslant L (a)$;
    \item[(3)] For every unital positive map $\Phi$ and self-adjoint $a$, we have $L (\Phi
    (a)) \leqslant L (a)$;
    \item[(4)] There exists $c > 0$ such that $h (T) = c \|T\|_1$ holds for all $T \in V$;
    \item[(5)] There exists $c > 0$ such that, for every self-adjoint $a$,
    \begin{equation}
      L (a) = \frac{\lambda_{\max} (a) - \lambda_{\min} (a)}{2
      c} .
    \end{equation}
    \item[(6)] There exists a constant $c > 0$ such that, for every pair of
    distinct states $\rho$ and $\sigma$, with
$ \Delta = \rho - \sigma = \sum_{j = 1}^r \lambda_j P_j$,
    the Hermitian matrix
    \begin{equation}
    	a_{\ast} = c\, \mathrm{sgn} (\Delta) = c
    	\sum_{\lambda_j \neq 0} \frac{\lambda_j}{| \lambda_j |} P_j
    \end{equation}
    is an optimal element.
  \end{enumerate}
\end{theorem}

\begin{example}[Trace-Distance Model] \label{ex2} Following a construction similar to that in Ref.~\cite{Lin3}, we construct a spectral triple with the quantum trace distance as follows.  For $n \geqslant 2$, define
  \[ \mathcal{A}= \mathbb{M}_n (\mathbb{C}), \qquad \mathcal{H}=\mathbb{C}^n \otimes
     \mathbb{C}^n, \qquad \pi (a) = a \otimes \mathbb{I}_n, \qquad D = \frac{1}{2} F, \]
  where $F$ denotes the flip operator defined by
  \[ F (u \otimes v) = v \otimes u, \qquad u, v \in \mathbb{C}^n . \]
  $F$ admits the explicit representation
  \[ F = \sum_{i, j = 1}^n |j \rangle \langle i| \otimes |i \rangle \langle
     j|. \]
By definition, we have
  \[ F^2 = \mathbb{I}_{\mathcal{H}}, \qquad F^{\dag} = F, \qquad F^{\dag} F = FF^{\dag}
     = \mathbb{I}_{\mathcal{H}} . \]
  Thus, $F$ is both self-adjoint and unitary.
For any $a \in \mathbb{M}_n (\mathbb{C})$, we have
\[ F (a \otimes \mathbb{I}_n)  (u \otimes v) = F (au \otimes v) = v \otimes au = (\mathbb{I}_n \otimes a)  (v \otimes u) = (\mathbb{I}_n \otimes a) F (u \otimes v) .
  \]
Consequently, $F (a \otimes \mathbb{I}_n)=(\mathbb{I}_n \otimes a) F$.

From $D = F / 2$ and $\pi (a) = a \otimes \mathbb{I}_n$, we obtain
\begin{align*}
    {}[D, \pi (a)] & = \frac{1}{2}  [F, a \otimes \mathbb{I}_n] = \frac{1}{2}  (F (a \otimes \mathbb{I}_n) - (a \otimes \mathbb{I}_n) F)\\
    & = \frac{1}{2}  ((\mathbb{I}_n \otimes a) F - (a \otimes \mathbb{I}_n) F) = \frac{1}{2}  (\mathbb{I}_n \otimes a - a \otimes \mathbb{I}_n) F.
  \end{align*}
Since $F$ is unitary and the operator norm is invariant under right multiplication by a unitary operator,
\begin{equation}\label{iaai}
 L (a) = \|[D, \pi (a)]\|_{op} = \frac{1}{2}  \|(\mathbb{I}_n \otimes a - a \otimes \mathbb{I}_n) F\|_{op} = \frac{1}{2}  \|\mathbb{I}_n \otimes a - a \otimes \mathbb{I}_n \|_{op} .
\end{equation}
Let $a=a^{\dagger}$ be a self-adjoint matrix
with eigenvalues $\lambda_1, \lambda_2, \cdots,
  \lambda_n$. Then the eigenvalues of $\mathbb{I}_n \otimes a - a \otimes \mathbb{I}_n$ are given by
  \[ \lambda_j - \lambda_i, \qquad 1 \leqslant i, j \leqslant n. \]
  Thus, its operator norm equals the maximum absolute value of its eigenvalues:
\[ \|\mathbb{I}_n \otimes a - a \otimes \mathbb{I}_n \|_{op} = \max_{1 \leqslant i, j
    \leqslant n} | \lambda_j - \lambda_i | =  \lambda_{\max} (a) - \lambda_{\min} (a) .
  \]
Substituting the above result into \eqref{iaai} yields
  \begin{equation}
    \label{eq:flip-L-explicit} L (a) = \frac{\lambda_{\max} (a) -
    \lambda_{\min} (a)}{2} .
  \end{equation}
  Therefore, by Theorem \ref{thm21}, the spectral distance between any two states $\rho, \sigma$ is given by
  \begin{equation}
    \label{eq:flip} d_D (\rho, \sigma) = \| \rho - \sigma \|_1 .
  \end{equation}
\end{example}

The equivalent conditions in Theorem \ref{thm16}
and those in Theorem \ref{thm21} each imply the
equivalent conditions in Theorem \ref{thm10}.
However, the converse implications do not hold
in general when $n\geqslant 3$.

\begin{corollary} \label{cor:dimension} When $n = 2$, the three families of conditions established in Theorems \ref{thm10}, \ref{thm16}, and \ref{thm21} are equivalent. When $n \geqslant 3$, contractivity under all radial projections and contractivity under all quantum channels are incompatible, although each implies unitary invariance.
\end{corollary}

\begin{proof} By Theorem \ref{thm10}, unitary invariance of the spectral distance is equivalent to that of $L$, i.e.,
  \begin{equation}
    \label{eq:dimension-unitary} L (UaU^{\dag}) = L (a), \qquad \forall U \in
    \mathcal{U} (\mathcal{A}), \quad \forall a = a^{\dag} .
  \end{equation}
  By Theorem \ref{thm16}, contractivity under all radial projections is equivalent to the existence of $\kappa
  > 0$ such that
  \begin{equation}
    \label{eq:dimension-HS-L} L (x) = \kappa \|x\|_2, \qquad \forall x \in V,
  \end{equation}
  and is also equivalent to
  \begin{equation}
    \label{eq:dimension-HS-h} h (T) = \kappa^{- 1} \|T\|_2, \qquad \forall T
    \in V.
  \end{equation}
  By Theorem \ref{thm21}, contractivity under all quantum channels is equivalent to the existence of $c >
  0$ such that
  \begin{equation}
    \label{eq:dimension-trace-h} h (T) = c \|T\|_1, \qquad \forall T \in V,
  \end{equation}
  and is also equivalent to
  \begin{equation}
    \label{eq:dimension-diameter-L} L (a) = \frac{\lambda_{\max} (a) -
    \lambda_{\min} (a)}{2 c}, \qquad \forall a = a^{\dag} .
  \end{equation}

  When $n = 2$, assume that $L$ is unitarily invariant.
  
Let $x$ be an arbitrary nonzero element of $V$,
  \[ x \in V = \{x \in \mathbb{M}_2 (\mathbb{C}) : x = x^{\dag}, \mathrm{Tr} (x) = 0\}
     . \]
  Since $x$ is a traceless self-adjoint matrix, its eigenvalues are $s$ and $-s$ for some $s>0$. There exists a unitary matrix $U \in U (2)$ such that
  \[ x = U \left(\begin{array}{cc}
       s & 0\\
       0 & - s
     \end{array}\right) U^{\dag} = sU \sigma_3 U^{\dag} . \]
  By unitary invariance of $L$, we obtain
\[ L (x) = L (sU \sigma_3 U^{\dag})  = sL (U \sigma_3 U^{\dag}) = sL (\sigma_3) . 
  \]
  On the other hand, by the definition of the Hilbert-Schmidt norm,
\[ \|x\|_2 = \sqrt{\mathrm{Tr} (x^2)} = \sqrt{s^2 + (- s)^2} = \sqrt{2}  \, s. 
  \]
  Therefore,
  \[ s = \frac{\|x\|_2}{\sqrt{2}},\]
and
  \[ L (x) = \frac{\|x\|_2}{\sqrt{2}} L (\sigma_3) = \kappa \|x\|_2, \qquad
     \forall x \in V, \]
  where
  \begin{equation}
    \label{eq:dimension-kappa} \kappa = \frac{L (\sigma_3)}{\sqrt{2}} > 0.
  \end{equation}
  When $x = 0$, the above equality also holds.
  
Since the eigenvalues of $x$ are $s, - s$, and hence
  \[ L (x) = sL (\sigma_3) = \frac{s - (- s)}{2} L (\sigma_3) =
     \frac{\lambda_{\max} (x) - \lambda_{\min} (x)}{2 c}, \]
  where
  \begin{equation}
    \label{eq:dimension-two-constant} c = \frac{1}{L (\sigma_3)} =
    \frac{1}{\sqrt{2} \kappa} > 0.
  \end{equation}
  In conclusion, when $n = 2$, the conditions in Theorems \ref{thm10}, \ref{thm16}, and \ref{thm21} are all equivalent.

Now suppose that $n \geqslant 3$ and that contractivity under all radial projections and contractivity under all quantum channels both hold. Then there exist constants $\kappa, c > 0$ such that
  \[ h (T) = \kappa^{- 1} \|T\|_2 = c \|T\|_1, \qquad \forall T \in V. \]
  For any nonzero $T \in V$, dividing both sides by $c \|T\|_2$ gives
  \begin{equation}
    \label{eq:dimension-constant-ratio}  \frac{\|T\|_1}{\|T\|_2} =
    \frac{1}{c \kappa} .
  \end{equation}
  This means that the ratio
  $\|T\|_1/\|T\|_2$
  must be independent of the choice of the nonzero element $T\in V$.
  
  However, when $n \geqslant 3$, consider the two traceless self-adjoint matrices
  \[ T_1 = \mathrm{diag} (1, - 1, 0, \ldots, 0), \quad T_2 = \mathrm{diag} (1,
     1, - 2, 0, \ldots, 0) . \]
Obviously,
$ T_1, T_2 \in V \setminus \{0\} $. Direct calculation gives
  \begin{equation}
    \label{eq:dimension-ratio-T1} \frac{\|T_1 \|_1}{\|T_1 \|_2} = \sqrt{2}
    \neq \frac{\|T_2 \|_1}{\|T_2 \|_2} = \frac{4}{\sqrt{6}} .
  \end{equation}
This is a contradiction.
  
  Therefore, when $n \geqslant 3$, there do not exist positive constants $c, \kappa$ such that
  \[ h (T) = c \|T\|_1 = \kappa^{- 1} \|T\|_2 \]
  both hold for every $T \in V$.
Hence, contractivity under all radial projections and contractivity under all quantum channels are incompatible.  
\end{proof}

\begin{example} \label{ex:pauli}  For $n = 2$, following the construction in Ref.~\cite{LX}, consider the following spectral triple:
  \[ \mathcal{A}= \mathbb{M}_2 (\mathbb{C}), \qquad \mathcal{H}=\mathbb{C}^2 \otimes
     \mathbb{C}^2,\qquad \pi (a) = \mathbb{I}_2 \otimes a,  \]
  \[ D = \frac{1}{4} (\mathbb{I}_2 \otimes \mathbb{I}_2 +
     \sigma_1 \otimes \sigma_1 + \sigma_2 \otimes \sigma_2 + \sigma_3 \otimes
     \sigma_3), \]
  where $\sigma_j$ are the Pauli matrices.
  
  Consider the spectral distance between two states $\rho$ and $\sigma$. Let $\Delta = \rho - \sigma$, whose eigenvalues are $s$ and $-s$, with $s\geqslant 0$.
 The trace-norm distance between the states $\rho,
  \sigma$ is given by
  \[ d_{\mathrm{tr}} (\rho, \sigma) = \| \rho - \sigma \|_1 = 2 s,
  \]
while the Hilbert-Schmidt distance is given by
\[d_{\mathrm{HS}} (\rho, \sigma) = \| \rho - \sigma \|_2 = \sqrt{2} s = \frac{1}{\sqrt{2}} d_{\mathrm{tr}} (\rho, \sigma) .\]  
  
Using the result of Ref.~\cite{Lin3},
the Lipschitz norm is
\[ L (x) =\|x\|_{op}= \frac{\lambda_{\max} (x) - \lambda_{\min} (x)}{2} = \frac{1}{2}
\|x\|_1 = \frac{1}{\sqrt{2}} \|x\|_2, \quad x \in V,\]  
and the spectral distance between the states $\rho,
\sigma$ is
  \[  d_D (\rho, \sigma)=\| \rho - \sigma \|_1 = d_{\mathrm{tr}} (\rho, \sigma) = \sqrt{2}  \, d_{\mathrm{HS}} (\rho, \sigma) .
    \]
When $\rho \neq \sigma$, the unique traceless optimal element is given by
  \[ a_{\ast} = \frac{\Delta}{L (\Delta)} =
    \frac{2 (\rho - \sigma)}{\| \rho - \sigma \|_1} = \frac{\sqrt{2}  (\rho -
    \sigma)}{\| \rho - \sigma \|_2} .
  \]
Thus, the spectral distance induced by this
spectral triple is proportional to both the
trace-norm distance and the Hilbert-Schmidt
distance. Moreover, it is unitarily invariant,
and every pair of distinct states admits a
unique traceless proportional optimal element.
\end{example}

\section{Discussion and Conclusions}\label{sec9}

In this paper, we have investigated the relationships among unitary invariance, the structure of optimal elements, and contractivity of spectral distances in finite-dimensional spectral triples over full matrix algebras. Under the assumptions of a unital representation and finite spectral distances, the duality between the Lipschitz norm on traceless Hermitian matrices and the norm inducing the associated state-space metric provides a common mathematical framework for these properties.

The first main result, Theorem~\ref{thm10}, establishes that unitary invariance is not merely a symmetry of the spectral distance itself. It is equivalent to a family of geometric and algebraic conditions on the Lipschitz unit ball, the Lipschitz seminorm, and the optimal elements. In particular, the existence of at least one commuting optimal element for 
every pair of distinct states implies that every optimal element commutes with the corresponding state difference. This equivalence links a global symmetry of the state-space metric to a property of the solutions of its defining optimization problem. The computational significance of this equivalence is demonstrated by Theorem~\ref{thm11}, which reduces the optimization to ordered eigenvalues and thus eliminates the need to optimize independently over matrix eigenvectors.

The second main result, Theorem~\ref{thm16}, identifies a stronger geometric property: the existence of proportional optimal elements for every pair of distinct states. Although commutativity alone does not generally imply proportionality, requiring the existence of a proportional optimal element for every pair of distinct states forces the Lipschitz unit ball to be a Hilbert-Schmidt ball up to an overall scaling. These conditions are also equivalent to contractivity of every radial projection with respect to the Lipschitz norm. The associated spectral distance is proportional to the Hilbert-Schmidt distance.
This is a rigidity result: a global condition on the action of radial projections determines the geometry of the Lipschitz norm up to an overall scale. The uniqueness of the traceless optimal element is therefore a consequence of this Euclidean metric structure rather than an additional assumption.

The third main result, Theorem~\ref{thm21}, provides an information-theoretic characterization of another class of spectral distances. Contractivity under all quantum channels is equivalent to contractivity of the Lipschitz seminorm under all unital completely positive maps, and also under all unital positive maps. These conditions imply that the spectral distance is proportional to the quantum trace distance. Consequently, within the setting considered in this paper, the data-processing property for arbitrary quantum channels singles out the trace-norm distance among the spectral distances, up to a positive multiplicative constant.

A particularly important distinction concerns the dimension of the matrix algebra. For $n=2$, every nonzero traceless Hermitian matrix has two opposite eigenvalues, and hence its trace norm is proportional to its Hilbert-Schmidt norm. Accordingly, the three families of conditions in Theorems~\ref{thm10}, \ref{thm16}, and \ref{thm21} are equivalent. For $n\geqslant3$, however, the Hilbert--Schmidt and trace norms are no longer proportional on $V$. Both types of spectral distances are unitarily invariant, but global radial-projection contractivity and contractivity under arbitrary quantum channels cannot hold simultaneously. This distinction also clarifies why the contractivity of a spectral distance under all unital quantum channels must not be confused with contractivity under all quantum channels.

Explicit spectral triples realizing these two types of distances have been constructed in Examples~\ref{ex:HS} and \ref{ex2}. These constructions provide explicit geometric models for quantum systems of arbitrary finite dimension in the framework of noncommutative geometry. Their contrasting metric properties also illustrate how different choices of the Dirac operator can lead to different geometric and information-theoretic properties, even when the algebra, Hilbert space, and representation are fixed.

From a physical perspective, simultaneous unitary invariance is a natural requirement for a distance intended to quantify the distinguishability of quantum states independently of a common unitary transformation. Nevertheless, for a spectral distance, the Dirac operator represents additional geometric information and is kept fixed in the definition of unitary invariance used here. Invariance under all unitary conjugations is therefore a substantive restriction on the induced metric rather than an automatic consequence of quantum mechanics. A spectral distance designed to probe a particular background geometry may instead be sensitive to transformations that do not preserve that geometry. Similarly, contractivity under arbitrary quantum channels is a natural requirement for an information-theoretic distinguishability measure, but it need not be imposed on every geometry-dependent distance.

These observations suggest an inverse approach to the construction of spectral triples. Instead of starting with a Dirac operator and subsequently computing the induced spectral distance, one may first specify the desired metric symmetries, the structure of optimal elements, or the relevant classes of contractive maps. The equivalences established in this paper then provide criteria for selecting or constructing Dirac operators compatible with those requirements. Such criteria concern the metric structure induced by the commutators, rather than a unique determination of the Dirac operator itself.

These results can help us to understand the relationships among Connes spectral distances, Lipschitz norms, and optimal elements.
They also establish connections between noncommutative metric geometry and quantum information theory.
The explicit constructions provide concrete examples for studying the metric geometry of finite-dimensional spectral triples. They can help us to study how to describe quantum states in the framework of noncommutative geometry.

\section*{Acknowledgments}
This work is partly supported by the
Guangdong Basic and Applied Basic Research Foundation (Grant No.
2024A1515010380), the 2024 Guangdong Province Education Science Planning
Project (Higher Education Special) (Grant No. 2024GXJK455), and the 2024 Guangdong
Higher Education Teaching Reform Project.

\section*{Appendix: Proof of Lemma \ref{Lem3}}\hypertarget{lem3a}{}

\begin{proof} First, let us prove \eqref{eq:traceholder}. Consider the singular value decomposition of $C$,
	\[ C = U \Sigma V^{\dag}, \qquad \Sigma = \mathrm{diag} (s_1, \ldots, s_n),
	\]
	where $U$ and $V$ are unitary matrices and $s_j \geqslant 0$ are the singular values of $C$.
	By cyclicity of the trace,
	\[ \mathrm{Tr} (AC) = \mathrm{Tr} (V^{\dag} AU \Sigma) . \]
	Therefore,
	\[ | \mathrm{Tr} (AC) | \leqslant \sum_{j = 1}^n s_j | (V^{\dag} AU)_{jj} | \leqslant \|V^{\dag} AU\|_{op}  \sum_{j = 1}^n s_j = \|A\|_{op} \|C\|_1 . \]

	Next, let us prove \eqref{eq:tracedual}. By \eqref{eq:traceholder}, when $\|Z\|_{op} \leqslant 1$,
	\[ | \mathrm{Tr} (ZC) | \leqslant \|Z\|_{op} \|C\|_1 \leqslant \|C\|_1 . \]
	On the other hand, using the singular value decomposition above, define
	\[ Z_0 = VU^{\dag} . \]
	Since $Z_0$ is unitary, we have
	$ \|Z_0 \|_{op} = 1$,
	and
	\[ \mathrm{Tr} (Z_0 C) = \mathrm{Tr} (VU^{\dag} U \Sigma V^{\dag}) = \mathrm{Tr} (\Sigma) = \|C\|_1 . \]
	Therefore, we have
	\[ \|C\|_1 = \max_{\|Z\|_{op} \leqslant 1} | \mathrm{Tr} (ZC) | . \]
	
	If $C = C^{\dag}$, we have the spectral decomposition
	\[ C = \sum_{j = 1}^n a_j | a_j \rangle \langle a_j | . \]
	Define
	\[ Z_0 = \mathrm{sgn} (C) = \sum_{a_j \neq 0} \frac{a_j}{| a_j |} | a_j
	\rangle \langle a_j |, \]
	where $\mathrm{sgn} (C)$ is defined by spectral decomposition and is zero on the zero-eigenvalue subspace.  
	Then
	\[ Z_0 = Z_0^{\dag}, \qquad \|Z_0 \|_{op} \leqslant 1, \]
	and
	\[ Z_0 C = \sum_{j = 1}^n | a_j | \cdot | a_j \rangle \langle a_j | .
	\]
	Therefore,
	\[ \mathrm{Tr} (Z_0 C) = \sum_{j = 1}^n | a_j | = \|C\|_1 . \]
	Combining this identity with \eqref{eq:tracedual}, we obtain
	\[ \|C\|_1 = \max_{\substack{Z = Z^{\dag}\\\|Z\|_{op} \leqslant 1}}
	\mathrm{Tr} (ZC) . \]

	Finally, we prove \eqref{eq:ideal}. Using the dual representation of the trace norm in \eqref{eq:tracedual},
	\[ \|AC\|_1 = \max_{\|Z\|_{op} \leqslant 1} | \mathrm{Tr} (ZAC) | \leqslant \max_{\|Z\|_{op} \leqslant 1} \|ZA\|_{op}
	\|C\|_1 \leqslant \|A\|_{op} \|C\|_1, \]
	where the last inequality follows from
	$ \|ZA\|_{op} \leqslant \|Z\|_{op} \|A\|_{op} $.
	Similarly, by cyclicity of the trace,
	\[ \|CA\|_1 = \max_{\|Z\|_{op} \leqslant 1} | \mathrm{Tr} (ZCA) | = \max_{\|Z\|_{op} \leqslant 1} | \mathrm{Tr} (AZC) | \leqslant\max_{\|Z\|_{op} \leqslant 1} \|AZ\|_{op}
	\|C\|_1 \leqslant\|A\|_{op} \|C\|_1 . \]
	Therefore,
	\[ \|AC\|_1, \|CA\|_1 \leqslant\|A\|_{op} \|C\|_1 . \]
	This completes the proof.
\end{proof}

\end{document}